\documentclass{article}
\usepackage{graphicx} 
\usepackage[utf8]{inputenc}
\usepackage[margin=1in]{geometry}
\usepackage{setspace}
\usepackage{tikz}
\usetikzlibrary{shapes.geometric, arrows.meta, positioning}
\usepackage{amsmath, amssymb, amsbsy, amsthm, mathtools}
\newtheorem{theorem}{Theorem}[section]
\newtheorem{lemma}[theorem]{Lemma}
\newtheorem{proposition}[theorem]{Proposition}
\usepackage{tikz}
\usepackage{xcolor}
\usetikzlibrary{arrows.meta, positioning, calc}

\usepackage{graphicx}
\usepackage{epstopdf}
\usepackage{tikz}
\usetikzlibrary{arrows.meta, positioning}
\usepackage{caption}
\usepackage{subcaption}

\usepackage{booktabs}
\usepackage{array}
\usepackage{tabularx}
\usepackage{adjustbox}
\usepackage{makecell}
\usepackage{multicol}
\usepackage{multirow}
\usepackage{float}

\usepackage{color, soul}
\usepackage{verbatim}
\usepackage{cases}
\usepackage{enumerate}
\usepackage{times}
\usepackage{cite}
\usepackage{hyperref}
\title{Complexity and Stability of a Bump Function Based Temperature dependent Plankton system}
\begin{document}
	\date{}
	\maketitle
	\author{
		Dheeraj Kumar$^{1}$, Poulomi Basak$^{2}$, Abhishek Kumawat$^{1}$, Jai Prakash Tripathi$^{1,*}$ and Satish Kumar Tiwari$^{2}$ \\[6pt]
		$^{1}$Department of Mathematics, Central University of Rajasthan, Kishangarh, Rajasthan, India \\
		$^{2}$Rajiv Gandhi Institute of Petroleum Technology Sivasagar Campus, Sivasagar 785697, Assam, India \\
		$^{*}$Corresponding author: \texttt{jaiprakashmath@curaj.ac.in}
	}
		\begin{abstract}
			Phytoplankton and zooplankton are essential to marine ecosystems, regulating primary productivity and carbon cycling. Climate-driven temperature changes affect their growth, mortality, and interactions, highlighting the need for temperature-dependent mathematical models to understand plankton dynamics and ecosystem sustainability. In this study, we developed a three-compartmental mathematical model that explicitly couples surface water temperature with phytoplankton and zooplankton population. The proposed model is incorporated with a smooth bump function to describe phytoplankton growth. Temperature-induced zooplankton mortality is represented by an exponential function, while the cooling effect associated with the biological carbon pump establishes a feedback between plankton abundance and surface water temperature. The mathematical analysis addresses the positivity, boundedness, and permanence of solutions, together with the existence and stability of biologically feasible equilibrium points. The system exhibits Hopf bifurcation with respect to half-saturation constant for zooplankton ingestion and transcritical bifurcation with respect to zooplankton assimilation efficiency. Numerical simulations illustrate the variations of phytoplankton growth and zooplankton mortality with respect to temperature. The time series diagrams and corresponding phase portraits reveal that higher values of half-saturation constant for zooplankton ingestion induce stable coexistence. Two-parameter bifurcation diagrams further demonstrate that strong grazing interactions, anthropogenic warming, and increased thermal sensitivity of zooplankton mortality can destabilize plankton coexistence, while enhanced biothermal cooling can promote stability. Furthermore, thermal thresholds for the existence of the coexistence equilibrium and analytical conditions associated with fold bifurcation are investigated, providing insights into potential hysteresis under changing climatic conditions. Overall, the study highlights the importance of reciprocal interactions between thermal processes and plankton dynamics in understanding ecosystem stability, ecological resilience, and potential regime shifts under global warming.
			\newline\newline
			\textbf{Keywords:}\quad Temperature, Plankton, Bump function, Hysteresis, Hopf bifurcation, Numerical Simulations
			\newline\newline
			\textbf{MSC 2020:}\quad 92D25, 92D40, 34C23, 34D20, 37N25
		\end{abstract}
		\section{Introduction}
	
Phytoplankton and zooplankton form the base of marine food webs. They help drive global chemical cycles and keep ocean food webs stable. Using sunlight, photosynthetic phytoplankton take in dissolved inorganic carbon and convert it into organic biomass, releasing oxygen in the process \cite{sekerci2015mathematical,buesseler2020metrics}. Even though they make up less than 1\% of plant life on Earth, marine phytoplankton produce about 50\% to 80\% of our oxygen \cite{noaaoceanoxygen}. They also fix about 45 to 50 gigatons of carbon each year through the biological carbon pump \cite{falkowski1998biogeochemical}. By taking up carbon at the surface, phytoplankton lower the partial pressure of $\text{CO}_2$ in surface waters \cite{buesseler2020metrics,sarkar2025modeling}. Zooplankton feed on phytoplankton and transfer this energy to small fish, larger predators, and commercial fisheries \cite{sekerci2015mathematical}. At the same time, zooplankton help transport organic carbon to the deep ocean through sinking fecal pellets and vertical migration, which helps regulate the air--sea $\text{CO}_2$ balance and global warming \cite{buesseler2020metrics,sarkar2025modeling}. In addition, zooplankton grazing keeps rapid phytoplankton growth in check, preventing harmful algal blooms and maintaining ecosystem balance \cite{zhao2022cell}. Because plankton support marine food chains, stabilize ecosystems, and regulate climate, studying the dynamics of plankton systems is essential.

However, plankton and wider marine life are very sensitive to water temperature. Ocean warming alters plankton metabolic rates, increases upper-ocean stratification, and reduces net primary productivity \cite{behrenfeld2006climate,boscolo2018temperature}. It can also disrupt the timing between phytoplankton growth and zooplankton grazing \cite{edwards2004impact,edwards2013impacts}. These thermal changes are driven by ongoing global warming. Human-induced greenhouse gas emissions, mainly from fossil fuel burning and deforestation, trap excess heat in the atmosphere and create an energy imbalance \cite{cheng2024new}. Through air--sea heat exchange, this trapped heat continuously warms the upper ocean. According to the IPCC, global mean surface temperature has risen by about $1.1\,^{\circ}\text{C}$ above pre-industrial levels (1850--1900), with the upper $700\,\text{m}$ of the ocean absorbing over $90\%$ of this excess heat \cite{ipcc2021physical}. Consequently, global mean sea surface temperatures have warmed by nearly $0.11\,^{\circ}\text{C}$ per decade since 1971, while marine heatwaves have grown more frequent, intense, and long-lasting \cite{cheng2022another}. This sustained upper-ocean warming suppresses nutrient upwelling and destabilizes marine habitats. Because marine food webs, global fisheries, and climate balance are closely tied to human well-being, understanding how temperature shapes plankton dynamics has become an urgent scientific priority \cite{doney2012climate,hutchins2024feedbacks}.
		
		Mathematical modeling has become a powerful tool for studying how global warming affects marine plankton systems. Sekerci and Petrovskii \cite{sekerci2015mathematical} formulated a coupled phytoplankton--zooplankton--oxygen model to examine the macro-level risks of ocean warming. Their results showed that when warming lowers primary production past a critical threshold, the ecosystem can cross a tipping point and suffer abrupt oxygen depletion. From a physical standpoint, Jurado et al. \cite{jurado2015vibrational} explained how atmospheric $\text{CO}_2$ absorbs outgoing infrared radiation and transfers energy through molecular collisions, driving global greenhouse warming. Building on this climate--biology link, Sarkar et al. \cite{sarkar2025modeling} developed a coupled model of atmospheric $\text{CO}_2$, phytoplankton, and zooplankton under warming conditions. They demonstrated how rising human emissions reshape plankton population dynamics and weaken biological carbon uptake. In related work on bloom dynamics, Zhao et al. \cite{zhao2022cell} analyzed how rapid phytoplankton growth under favorable conditions can trigger harmful algal blooms when grazing control is weak.
		
		Several researchers have focused specifically on how temperature changes alter predator--prey interactions between phytoplankton and zooplankton. Upadhyay et al. \cite{upadhyay2018effect} studied a temporal phytoplankton--zooplankton model under thermal forcing. They used a Gaussian curve for phytoplankton growth and an exponential function for zooplankton mortality, showing how warming shifts equilibrium states and triggers oscillatory dynamics. Later, Upadhyay et al. \cite{upadhyay2019spatial} extended this framework to a spatial reaction--diffusion system. Their spatial analysis revealed how temperature variations interact with diffusion to govern microalgal patchiness and species persistence. Incorporating nonlinear predation, Zhao et al. \cite{zhao2020effect} analyzed a thermally forced model with a Holling Type-III functional response. They showed that temperature changes and nonlinear grazing combine to generate rich bifurcations, stability switches, and multi-stability regimes. Other studies have also examined periodic thermal forcing and time delays in diffusive plankton systems, showing that seasonal temperature cycles and delayed responses can induce Hopf and Turing--Hopf bifurcations \cite{zhou2026turing}.
		
		Understanding the exact shape of temperature-dependent biological rates has also received growing attention in both experiments and modeling. In ecological theory, physiological rates such as growth, photosynthesis, and grazing typically follow unimodal thermal performance curves that rise to an optimal temperature and then decline at higher heat. Empirical laboratory studies support this pattern with clear upper and lower thermal limits. For example, Butterwick et al. \cite{butterwick2005diversity} measured the growth of the freshwater diatom \textit{Asterionella formosa} across temperatures from $2\,^{\circ}\text{C}$ to $30\,^{\circ}\text{C}$. Their experiments showed that growth peaked between $16\,^{\circ}\text{C}$ and $20\,^{\circ}\text{C}$ and dropped strictly to zero at $30\,^{\circ}\text{C}$. Similar empirical datasets across phytoplankton and zooplankton taxa confirm that thermal tolerance is bounded within finite temperature ranges rather than extending indefinitely. Together, these analytical and experimental studies provide a strong foundation for modeling temperature-driven plankton dynamics.
		
		Despite these valuable contributions, two key gaps remain in existing thermal plankton models. First, most studies treat water temperature simply as an external parameter that affects plankton growth and mortality. They rarely include the two-way feedback showing how human activities warm the ocean and how plankton help cool it through carbon uptake. Second, choosing the right mathematical form for temperature-dependent growth remains a major challenge. Empirical studies show that marine phytoplankton growth rises to an optimal temperature and then drops sharply past upper thermal limits \cite{thomas2012global}. For example, laboratory experiments on \textit{Asterionella formosa} show that growth peaks between $16\,^{\circ}\text{C}$ and $20\,^{\circ}\text{C}$ and drops strictly to zero at $30\,^{\circ}\text{C}$ \cite{butterwick2005diversity}. However, standard Gaussian growth curves have infinite tails, so they falsely predict positive growth even at extreme, lethal temperatures \cite{grimaud2017modeling}. On the other hand, sharp piecewise cutoffs create non-smooth corners that make analytical bifurcation analysis difficult \cite{grimaud2017modeling}. Because temperature and plankton are strongly interconnected, capturing both two-way thermal feedback and strict biological thermal limits is essential for understanding ecosystem dynamics.
		
		To address these gaps, we formulate an autonomous three-compartment temperature--phytoplankton--zooplankton ($T$--$P$--$Z$) dynamical system that couples upper-ocean temperature with plankton dynamics. Instead of treating temperature as a fixed external factor, our framework includes the two-way feedback between anthropogenic warming and plankton-driven cooling. In addition, we model phytoplankton growth using a smooth, compactly supported $C^\infty$ bump function $\mu(T)$ that stays positive only within a finite thermal range $(T_{\text{opt}} - T_s, T_{\text{opt}} + T_s)$ and vanishes outside it. Our main objective is to understand how warming, thermal tolerance, and biological feedback jointly govern plankton survival and regime shifts. Fitting the bump function $\mu(T)$ to experimental growth data of \textit{Asterionella formosa} yields a low sum of squared errors ($\text{SSE} = 3.703173 \times 10^{-1}$), confirming a close match with empirical observations. Our analysis identifies an explicit upper thermal ceiling beyond which plankton coexistence is impossible and establishes stability conditions that guarantee long-term plankton survival. We also derive mathematical conditions for bifurcations and hysteresis, showing that once warming pushes the ecosystem past a critical threshold, slightly reducing emissions may not immediately restore the plankton population. Numerical simulations further demonstrate how key system parameters shape these coupled temperature--plankton dynamics.
		
		The remainder of this paper is organized as follows. Section~\ref{sec2} presents the mathematical formulation of the $T$--$P$--$Z$ model. Section~\ref{sec3} carries out the mathematical analysis, including positivity, boundedness, existence and local stability of boundary and interior equilibrium points, thermal existence windows, Hopf bifurcations, saddle-node tipping points, and hysteresis criteria. Section~\ref{Sec5} performs least-squares curve fitting of $\mu(T)$ to \textit{Asterionella formosa} data points to obtain the estimated thermal parameters. Section~\ref{sec4} presents numerical simulations that verify the analytical findings. Finally, Section~\ref{Sec6} concludes the study and summarizes the ecological implications.
	
					\section{Model Formulation}\label{sec2}
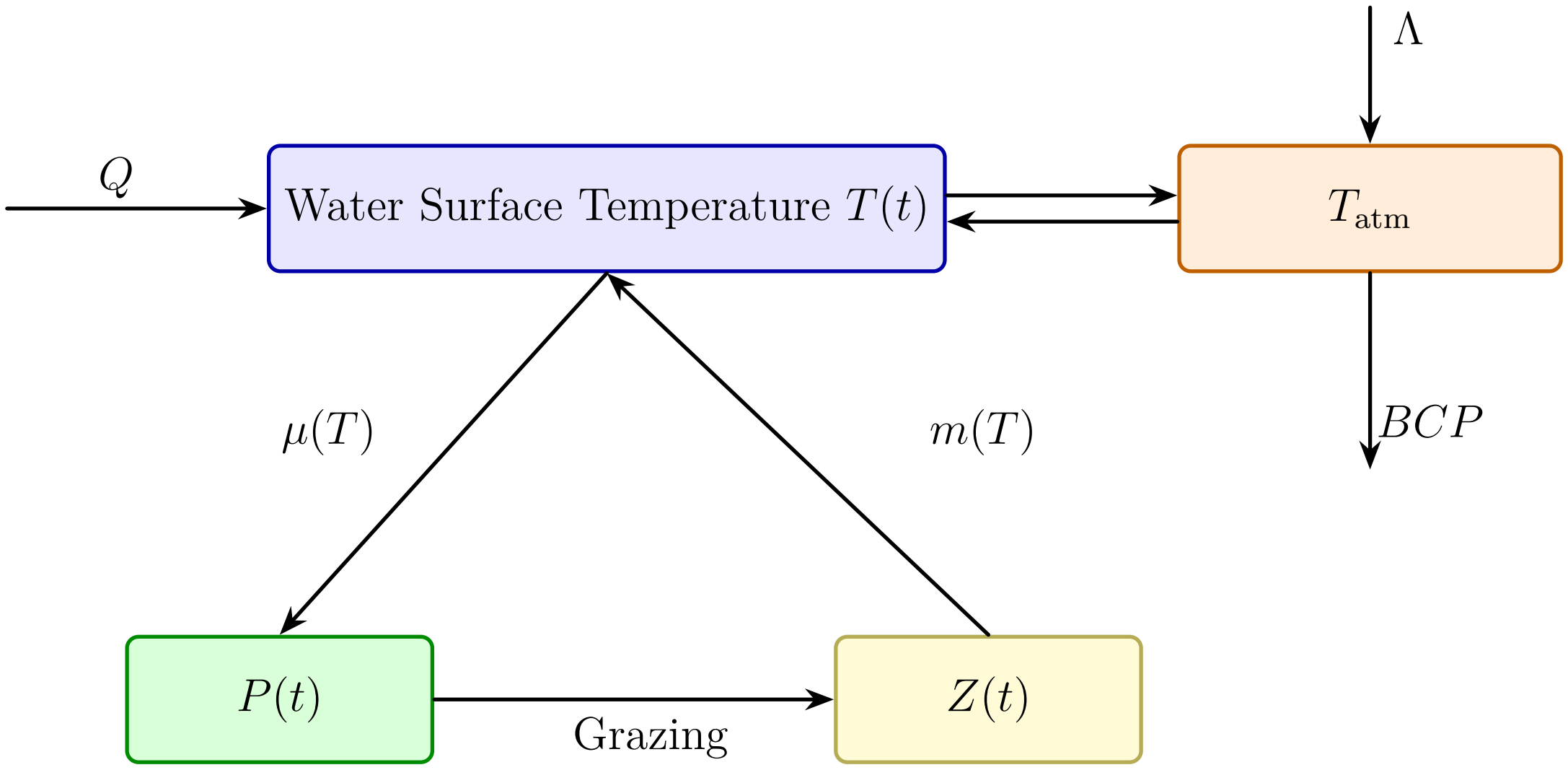
\begin{figure}[htbp]
						\centering
						
						\begin{tikzpicture}[
							>=Stealth,
							font=\large,
							line cap=round,
							line join=round,
							box/.style={
								rectangle,
								rounded corners=3pt,
								minimum height=1.15cm,
								align=center,
								line width=1pt,
								draw
							},
							flow/.style={
								->,
								>=Stealth,
								line width=1pt
							},
							exchange/.style={
								->,
								>=Stealth,
								line width=1pt
							}
							]
							
							
							\node[
							box,
							fill=blue!10,
							draw=blue!65!black,
							minimum width=6.2cm
							] (W) at (0,2)
							{\textbf{Water Surface Temperature} $T(t)$};

							\node[
							box,
							fill=orange!15,
							draw=orange!75!black,
							minimum width=3.5cm
							] (A) at (7,2)
							{$T_{\mathrm{atm}}$};

							\node[
							box,
							fill=green!15,
							draw=green!55!black,
							minimum width=2.8cm
							] (P) at (-3,-2.5)
							{$P(t)$};

							\node[
							box,
							fill=yellow!20,
							draw=yellow!65!black,
							minimum width=2.8cm
							] (Z) at (3.5,-2.5)
							{$Z(t)$};

							
							\draw[flow]
							(-5.5,2) -- (W.west);
							
							\node at (-4.5,2.28) {$Q$};

							
							\draw[exchange]
							([yshift=0.12cm]W.east)
							--
							([yshift=0.12cm]A.west);
							
							\draw[exchange]
							([yshift=-0.12cm]A.west)
							--
							([yshift=-0.12cm]W.east);

							
							\draw[flow]
							($(A.north)+(0,1.25)$) -- (A.north);
					
							\node at (7.35,3.65) {$\Lambda$};

							
							\draw[flow]
							(A.south) -- ++(0,-1.8);
							
							\node at (7.55,0.05) {$BCP$};
							
							
							\draw[flow]
							(W.south)
							--
							(P.north);
							
							\node at (-2.55,-0.05) {$\mu(T)$};
							
							
							\draw[flow]
							(Z.north)
							--
							(W.south);
							
							\node at (3.45,-0.05) {$m(T)$};

							
							\draw[flow]
							(P.east) -- (Z.west);
							
							\node at (0.40,-2.85) {Grazing};

						\end{tikzpicture}
						
						\caption{Flow diagram of the coupled temperature–phytoplankton–zooplankton ($T$–$P$–$Z$) model showing thermal exchange, anthropogenic forcing ($\Lambda$), and trophic interactions.}
						\label{fig:ecological_model}
					\end{figure}

					Marine ecosystems are complex networks shaped by interactions between living organisms and physical factors. Among these physical factors, water temperature plays a central role because it controls metabolism, cell division, and mortality across marine species \cite{eppley1972temperature, rose2007effect}. In particular, ocean warming strongly affects phytoplankton photosynthesis and primary production \cite{thomas2012environment}. At the same time, higher temperatures increase zooplankton metabolic demand and respiration losses \cite{hirst2003growth, savage2004effects}. To capture these coupled interactions, we formulate a three-compartment dynamical framework linking sea surface temperature ($T$), phytoplankton biomass ($P$), and zooplankton biomass ($Z$), as illustrated in Fig.~\ref{fig:ecological_model}. In this framework, plankton growth and mortality rates depend directly on water temperature. Meanwhile, the sea surface temperature evolves through a surface energy-balance equation that accounts for radiative heating, Newtonian air--sea heat exchange, and plankton-driven carbon feedbacks \cite{haney1971surface, kraus1967one-dimensional}.
					\subsection{Sea Surface Temperature Dynamics}
					
					The effective atmospheric boundary layer temperature, $T_{\text{atm}}(P, Z)$, reflects a balance between human-induced warming and biological carbon removal. Under natural climate equilibrium, the air stays at a baseline level, while human activities such as industrial growth and fossil fuel burning raise atmospheric $\text{CO}_2$ and add warming. Meanwhile, phytoplankton ($P$) and zooplankton ($Z$) cool the system through the biological carbon pump. Phytoplankton fix dissolved inorganic carbon during photosynthesis, lowering surface $\text{CO}_2$ and drawing carbon from the air. Zooplankton then graze on phytoplankton and export organic carbon to deep waters via sinking fecal pellets and daily vertical migration. Because this carbon export scales with grazing contact, it enters as a bilinear cooling term:
					\begin{equation}\label{eq:t_atm}
						T_{\text{atm}}(P, Z) = T_b + \Lambda - a P Z,
					\end{equation}
					where $T_b > 0$ is the baseline atmospheric temperature under natural equilibrium, $\Lambda \ge 0$ is the anthropogenic thermal forcing anomaly, and $a > 0$ is the biothermal cooling efficiency coefficient.
					
					Upper-ocean heat content changes under solar radiative input and air--sea heat exchange. Solar radiation warms the surface layer, while heat exchange across the air--sea interface follows Newton's law of cooling and pulls $T(t)$ toward $T_{\text{atm}}(P, Z)$. Combining both processes gives:
					\begin{equation}\label{eq:temperature}
						\frac{dT}{dt} = Q - \gamma \Big( T - T_{\text{atm}}(P, Z) \Big) = Q - \gamma \Big( T - (T_b + \Lambda - a P Z) \Big),
					\end{equation}
					where $Q > 0$ is the constant solar radiative heating rate and $\gamma > 0$ is the air--sea thermal exchange rate.
					\subsection{Phytoplankton Dynamics}
					
					Phytoplankton ($P$) form the primary autotrophic base of the marine food web. In the absence of grazing, phytoplankton biomass grows logistically up to an environmental carrying capacity $K$, which reflects self-shading and nutrient limits in the upper ocean. Water temperature acts as a key regulator of cell division, metabolism, and photosynthesis. Metabolic performance peaks at an optimal temperature $T_{\text{opt}}$. As sea surface temperature moves away from $T_{\text{opt}}$ toward upper or lower critical limits ($T_{\text{opt}} \pm T_s$), thermal stress and enzyme damage sharply reduce cellular activity. To keep growth strictly zero beyond lethal thermal limits without losing mathematical smoothness, the temperature-dependent intrinsic growth rate $\mu(T)$ is modeled by a smooth $C^\infty$ bump function:
					\begin{equation}\label{eq:growth_rate}
						\mu(T) = 
						\begin{cases} 
							\mu_0 \exp\left( -\dfrac{\sigma^{2}}{T_s^2 - (T - T_{\text{opt}})^2} \right), & \text{if } |T - T_{\text{opt}}| < T_s, \\[12pt] 
							0, & \text{if } |T - T_{\text{opt}}| \ge T_s, 
						\end{cases}
					\end{equation}
					where $\mu_0 > 0$ is the maximum intrinsic growth rate at the optimal temperature $T_{\text{opt}} > 0$, $T_s > 0$ is the thermal tolerance half-width defining the survival boundaries $T_{\text{opt}} \pm T_s$, and $\sigma > 0$ is the thermal sensitivity curvature parameter controlling how steeply growth drops near those limits.
					
					Alongside thermal regulation, phytoplankton suffer continuous loss from zooplankton grazing ($Z$). Because zooplankton ingestion and digestion require finite handling time, grazing saturates at high phytoplankton densities according to a Holling Type-II functional response. Subtracting this saturating grazing loss from temperature-regulated logistic growth gives the governing differential equation for phytoplankton biomass:
					\begin{equation}\label{eq:phytoplankton}
						\frac{dP}{dt} = \mu(T) P \left(1 - \frac{P}{K}\right) - \frac{g P Z}{h + P},
					\end{equation}
					where $K > 0$ is the environmental carrying capacity, $g > 0$ is the maximum specific grazing rate, and $h > 0$ is the half-saturation constant.
					
					\subsection{Zooplankton Dynamics}
					
					Zooplankton ($Z$) form the secondary heterotrophic trophic level and obtain energy by grazing on phytoplankton ($P$). Consumed phytoplankton biomass converts into new zooplankton biomass with an assimilation efficiency $e \in (0, 1)$.
					
					At the same time, zooplankton experience natural mortality. At a baseline reference temperature $T_{\text{ref}}$, mortality occurs at a constant per-capita rate $m_0$ ($\text{s}^{-1}$). However, as sea surface temperature rises above $T_{\text{ref}}$, zooplankton face higher metabolic stress, increased respiration costs, and lower dissolved oxygen availability. This temperature-driven increase in mortality is modeled by scaling the baseline rate exponentially:
					\begin{equation}\label{eq:zooplankton_mortality}
						m(T) = m_0 \exp\Big( k_Z (T - T_{\text{ref}}) \Big),
					\end{equation}
					where $m_0 > 0$ ($\text{s}^{-1}$) is the baseline mortality rate at the reference temperature $T_{\text{ref}} > 0$, and $k_Z > 0$ ($\text{K}^{-1}$) measures the thermal sensitivity of zooplankton mortality. Subtracting temperature-dependent mortality from assimilated grazing biomass gives the governing differential equation for zooplankton biomass:
					\begin{equation}\label{eq:zooplankton}
						\frac{dZ}{dt} = \frac{e g P Z}{h + P} - m(T) Z,
					\end{equation}
					where $e \in (0, 1)$ is the grazing assimilation efficiency, and $g$ and $h$ are the maximum specific grazing rate and half-saturation constant defined in \eqref{eq:phytoplankton}.
					\subsection{Complete Governing System}
					
					Combining the upper-ocean mixed-layer heat balance with the plankton population equations gives the complete three-dimensional autonomous dynamical system:
					\begin{equation}\label{system}
						\begin{aligned}
							\frac{dT}{dt} &= Q - \gamma \Big( T - (T_b + \Lambda - a P Z) \Big), \\[10pt]
							\frac{dP}{dt} &= \mu(T) P \left(1 - \frac{P}{K}\right) - \frac{g P Z}{h + P}, \\[10pt]
							\frac{dZ}{dt} &= \frac{e g P Z}{h + P} - m(T) Z,
						\end{aligned}
					\end{equation}
					subject to the non-negative initial conditions
					\begin{equation}\label{eq:initial_conditions}
						T(0) = T_0 > 0, \qquad P(0) = P_0 \ge 0, \qquad Z(0) = Z_0 \ge 0,
					\end{equation}
					where $\mu(T)$ and $m(T)$ are defined in \eqref{eq:growth_rate} and \eqref{eq:zooplankton_mortality}, respectively. All model parameters ($Q$, $\gamma$, $T_b$, $a$, $\mu_0$, $T_{\text{opt}}$, $T_s$, $\sigma$, $K$, $g$, $h$, $e$, $m_0$, $T_{\text{ref}}$, $k_Z$) are strictly positive constants, and $\Lambda \ge 0$.
	
		\begin{table}[htbp]
			\centering
			\small
			\begin{tabularx}{\textwidth}{l X l l l}
				\toprule
				\textbf{Parameters} & \textbf{Descriptions} & \textbf{Values} & \textbf{Units} & \textbf{Source} \\
				\midrule
				$Q$ & Solar radiative heating rate & 0.70 & $\text{K}\cdot\text{day}^{-1}$ & Assumed \\
				$\gamma$ & Air--sea thermal exchange rate & 1.00 & $\text{day}^{-1}$ & Assumed \\
				$T_b$ & Baseline atmospheric temperature & 293.15 & $\text{K}$ & \cite{boyd2013marine} \\
				$\Lambda$ & Anthropogenic thermal forcing anomaly & 0.80 & $\text{K}$ & Assumed \\
				$a$ & Biothermal cooling efficiency coefficient & 0.10 & $\text{K}\cdot\text{L}^2\cdot\text{mg}^{-2}$ & Assumed \\
				$\mu_0$ & Maximum intrinsic growth rate of phytoplankton & 0.25 & $\text{day}^{-1}$ & \cite{mieruch2010new} \\
				$K$ & Carrying capacity of phytoplankton & 50.00 & $\text{mg}\cdot\text{L}^{-1}$ & \cite{sarker2017phytoplankton} \\
				$T_{\text{opt}}$ & Optimal temperature for phytoplankton reproduction & 293.15 & $\text{K}$ & \cite{boyd2013marine, butterwick2005diversity} \\
				$T_s$ & Thermal tolerance window radius & 15.00 & $\text{K}$ & Assumed \\
				$\sigma$ & Thermal sensitivity curvature parameter & 2.00 & $\text{K}^2$ & Assumed \\
				$g$ & Maximum specific grazing rate & 0.70 & $\text{day}^{-1}$ & \cite{stel2009phytoplankton} \\
				$h$ & Half-saturation constant & 55.00 & $\text{mg}\cdot\text{L}^{-1}$ & Assumed \\
				$e$ & Grazing assimilation efficiency & 0.50 & $-$ & \cite{abe2013variation} \\
				$m_0$ & Baseline zooplankton mortality rate & 0.08 & $\text{day}^{-1}$ & \cite{edvardsen2002zooplankton} \\
				$T_{\text{ref}}$ & Reference temperature for baseline zooplankton mortality & 293.15 & $\text{K}$ & Assumed \\
				$k_Z$ & Thermal mortality sensitivity parameter & 0.05 & $\text{K}^{-1}$ & Assumed \\
				\bottomrule
			\end{tabularx}
			\caption{Summary of model parameters, physical interpretations, numerical values used for simulation results, units, and sources.}
			\label{tab:system_parameters}
		\end{table}
					\section{Mathematical analysis}\label{sec3}
				\subsection{Mathematical Well-Posedness: Positivity and Boundedness}
						
						To verify that system \eqref{system} is mathematically well-posed, physically consistent, and ecologically meaningful, we check that sea surface temperature stays strictly positive on the Kelvin scale ($T > 0\text{ K}$), while phytoplankton biomass and zooplankton biomass stay non-negative ($P \ge 0$, $Z \ge 0$) and bounded over time.
						
						Define the physically and biologically feasible region as
						\begin{equation}\label{eq:feasible_domain}
							\mathbb{R}^3_+ = \left\{ (T, P, Z) \in \mathbb{R}^3 \; \Big| \; T > 0, \; P \ge 0, \; Z \ge 0 \right\},
						\end{equation}
						where $T > 0$ ensures thermodynamic validity and $P \ge 0$, $Z \ge 0$ ensure non-negative plankton populations.
						\begin{lemma}\label{lem:plankton_positivity}
							If the initial state satisfies $P(0) > 0$ and $Z(0) > 0$, then phytoplankton biomass $P(t)$ and zooplankton biomass $Z(t)$ remain strictly positive for all $t > 0$.
						\end{lemma}
						
						\begin{proof}
							From the phytoplankton equation in \eqref{system}, we write
							\begin{equation*}
								\frac{dP}{dt} = P \left[ \mu(T)\left(1 - \frac{P}{K}\right) - \frac{g Z}{h + P} \right].
							\end{equation*}
							Integrating this equation yields
							\begin{equation*}
								P(t) = P(0) \exp\left( \int_0^t \left[ \mu(T(s))\left(1 - \frac{P(s)}{K}\right) - \frac{g Z(s)}{h + P(s)} \right] ds \right).
							\end{equation*}
							Since the exponential function is strictly positive and $P(0) > 0$, we obtain $P(t) > 0$ for all $t > 0$.
							
							Similarly, rewriting the zooplankton equation gives
							\begin{equation*}
								\frac{dZ}{dt} = \left( \frac{e g P(t)}{h + P(t)} - m(T(t)) \right) Z.
							\end{equation*}
							Integrating this equation yields
							\begin{equation*}
								Z(t) = Z(0) \exp\left( \int_0^t \left[ \frac{e g P(s)}{h + P(s)} - m(T(s)) \right] ds \right).
							\end{equation*}
							Since $Z(0) > 0$, it follows that $Z(t) > 0$ for all $t > 0$.
						\end{proof}
						
						\begin{proposition}[Boundedness of Phytoplankton Biomass]\label{prop:phyto_bound}
							Phytoplankton biomass $P(t)$ is uniformly bounded above for all $t \ge 0$ by
							\begin{equation}\label{eq:p_max}
								P(t) \le P_{\max} := \max\{P(0), K\}.
							\end{equation}
						\end{proposition}
						
						\begin{proof}
							Since grazing loss is non-negative $\left(\frac{g P Z}{h + P} \ge 0\right)$ and the intrinsic growth rate satisfies $\mu(T) \le \mu_0$, the phytoplankton equation in \eqref{system} gives
							\begin{equation}\label{eq:p_inequality}
								\frac{dP}{dt} \le \mu_0 P \left(1 - \frac{P}{K}\right).
							\end{equation}
							By standard comparison results for logistic differential equations \cite{chen2005nonlinear}, $P(t)$ is bounded above by $\max\{P(0), K\}$ for all $t \ge 0$, with $\limsup_{t \to \infty} P(t) \le K$.
						\end{proof}
						
						\begin{proposition}[Boundedness of Zooplankton Biomass]\label{prop:zoop_bound}
							Zooplankton biomass $Z(t)$ is uniformly bounded above for all $t \ge 0$ by a finite constant $Z_{\max} > 0$.
						\end{proposition}
						
						\begin{proof}
							We define $W(t) = e P(t) + Z(t)$. Differentiating $W(t)$ along solutions of \eqref{system} gives
							\begin{equation*}
								\frac{dW}{dt} = e \frac{dP}{dt} + \frac{dZ}{dt} = e \mu(T) P \left(1 - \frac{P}{K}\right) - m(T) Z.
							\end{equation*}
							Since $m(T) = m_0 \exp(k_Z(T - T_{\text{ref}})) \ge m_{\min} := m_0 \exp(-k_Z T_{\text{ref}}) > 0$ for all $T \ge 0$, and $\mu(T) \le \mu_0$ with $P(t) \le P_{\max}$, we obtain
							\begin{equation*}
								\frac{dW}{dt} \le e \mu_0 P_{\max} - m_{\min} Z.
							\end{equation*}
							Substituting $Z = W - e P \ge W - e P_{\max}$ gives
							\begin{equation*}
								\frac{dW}{dt} + m_{\min} W \le e (\mu_0 + m_{\min}) P_{\max}.
							\end{equation*}
							Integrating this linear differential inequality yields
							\begin{equation}\label{eq:z_max}
								Z(t) \le W(t) \le Z_{\max} := \max\left\{ e P(0) + Z(0),\; \frac{e (\mu_0 + m_{\min}) P_{\max}}{m_{\min}} \right\}
							\end{equation}
							for all $t \ge 0$.
						\end{proof}
						
						\begin{proposition}[Positivity and Boundedness of Sea Surface Temperature]\label{prop:temp_bounds}
							Suppose maximum biogenic cooling is not strong enough to offset baseline thermal forcing and drive sea surface temperature to $0\text{ K}$, that is,
							\begin{equation}\label{eq:thermal_positivity}
								T_b + \Lambda - a P_{\max} Z_{\max} > 0.
							\end{equation}
							Then, for any $T(0) > 0$, sea surface temperature $T(t)$ remains strictly positive and uniformly bounded within $[T_{\min}, T_{\max}]$ for all $t \ge 0$.
						\end{proposition}
						
						\begin{proof}
							Consider the sea surface temperature equation in \eqref{system}:
							\begin{equation*}
								\frac{dT}{dt} = Q - \gamma \Big( T - (T_b + \Lambda - a P Z) \Big).
							\end{equation*}
							Since $-a P Z \le 0$, which yields
							\begin{equation*}
								\frac{dT}{dt} \le Q + \gamma(T_b + \Lambda) - \gamma T.
							\end{equation*}
							Integrating this inequality gives the upper bound
							\begin{equation}\label{eq:t_max}
								T(t) \le T_{\max} := \max\left\{ T(0),\; T_b + \Lambda + \frac{Q}{\gamma} \right\}
							\end{equation}
							for all $t \ge 0$.
							
							On the other hand, substituting the upper bounds $P(t) \le P_{\max}$ and $Z(t) \le Z_{\max}$ gives
							\begin{equation*}
								\frac{dT}{dt} \ge Q + \gamma(T_b + \Lambda - a P_{\max} Z_{\max}) - \gamma T.
							\end{equation*}
							Under condition \eqref{eq:thermal_positivity} and $T(0) > 0$, comparison yields the strictly positive lower bound
							\begin{equation}\label{eq:t_min}
								T(t) \ge T_{\min} := \min\left\{ T(0),\; T_b + \Lambda - a P_{\max} Z_{\max} + \frac{Q}{\gamma} \right\} > 0
							\end{equation}
							for all $t \ge 0$. Combining \eqref{eq:t_max} and \eqref{eq:t_min} shows that $T(t) \in [T_{\min}, T_{\max}]$ with $T_{\min} > 0$ for all $t \ge 0$.
					\end{proof}
					
				\subsection{Permanence of the Coupled System}
						
						To show that all components persist over time without extinction or thermal collapse, we establish the permanence (uniform persistence) of system \eqref{system}. Because uniform upper bounds for $T(t)$, $P(t)$, and $Z(t)$ are already proved in Propositions~\ref{prop:phyto_bound}--\ref{prop:temp_bounds}, explosive growth or blow-up is already ruled out. We therefore focus on proving strictly positive lower bounds.
						
						System \eqref{system} is said to be \emph{permanent} \cite{hutson1992permanence} if there exists a compact set $\mathcal{B}_0 \subset \operatorname{int}(\mathbb{R}^3_+)$ such that every solution starting in $\operatorname{int}(\mathbb{R}^3_+)$ eventually enters $\mathcal{B}_0$ and stays inside it, satisfying
						\begin{equation}\label{eq:permanence_def}
							\liminf_{t \to \infty} T(t) \ge T_{\min} > 0, \qquad
							\liminf_{t \to \infty} P(t) \ge \epsilon_P > 0, \qquad
							\liminf_{t \to \infty} Z(t) \ge \epsilon_Z > 0
						\end{equation}
						for some positive constants $T_{\min}$, $\epsilon_P$, and $\epsilon_Z$.
						
						On the temperature interval $[T_{\min}, T_{\max}]$, we define the minimum phytoplankton intrinsic growth rate and the maximum zooplankton mortality rate as
						\begin{equation*}
							\mu_{\min} := \min_{T \in [T_{\min}, T_{\max}]} \mu(T), \qquad
							m_{\max} := m_0 \exp\Big(k_Z (T_{\max} - T_{\text{ref}})\Big).
						\end{equation*}
						
						\begin{theorem}[Permanence]\label{thm:permanence}
							Assume that condition \eqref{eq:thermal_positivity} holds and that $[T_{\min}, T_{\max}] \subset (T_{\text{opt}} - T_s, T_{\text{opt}} + T_s)$, so that $\mu_{\min} > 0$. Suppose further that
							\begin{equation}\label{cond:phytoplankton}
								\mu_{\min} > \frac{g Z_{\max}}{h}
							\end{equation}
							and
							\begin{equation}\label{cond:zooplankton}
								\frac{e g \epsilon_P}{h + \epsilon_P} > m_{\max},
							\end{equation}
							where $\epsilon_P \in (0, K)$ is the unique positive root of $\mu_{\min}\left(1 - \frac{P}{K}\right) = \frac{g Z_{\max}}{h + P}$. Then system \eqref{system} is permanent.
						\end{theorem}
						
						\begin{proof}
							By Proposition~\ref{prop:temp_bounds}, sea surface temperature satisfies $\liminf_{t \to \infty} T(t) \ge T_{\min} > 0$ and $T(t) \le T_{\max}$ for all $t \ge 0$. Also, by Proposition~\ref{prop:zoop_bound}, zooplankton biomass satisfies $Z(t) \le Z_{\max}$ for all $t \ge 0$.
							
							Using $T(t) \in [T_{\min}, T_{\max}]$ and $Z(t) \le Z_{\max}$ in the phytoplankton equation gives
							\begin{equation}\label{eq:p_lower_ineq}
								\frac{dP}{dt} \ge P \left[ \mu_{\min}\left(1 - \frac{P}{K}\right) - \frac{g Z_{\max}}{h + P} \right] =: P \, \Phi(P).
							\end{equation}
							Notice that $\Phi(0) = \mu_{\min} - \frac{g Z_{\max}}{h} > 0$ by \eqref{cond:phytoplankton}, $\Phi(K) = -\frac{g Z_{\max}}{h + K} < 0$, and $\Phi'(P) < 0$ for all $P \ge 0$. Thus, $\Phi(P) = 0$ has a unique root $\epsilon_P \in (0, K)$, and $\Phi(P) > 0$ for $0 \le P < \epsilon_P$. By comparison arguments, any solution with $P(0) > 0$ satisfies
							\begin{equation*}
								\liminf_{t \to \infty} P(t) \ge \epsilon_P > 0.
							\end{equation*}
							
							Hence, for any small $\delta \in (0, \epsilon_P)$, there exists $t_1 > 0$ such that $P(t) \ge \epsilon_P - \delta$ for all $t \ge t_1$. Since $\frac{P}{h + P}$ increases with $P$ and $m(T) \le m_{\max}$ on $[T_{\min}, T_{\max}]$, the zooplankton equation satisfies
							\begin{equation}\label{eq:z_lower_ineq}
								\frac{dZ}{dt} \ge \left( \frac{e g (\epsilon_P - \delta)}{h + \epsilon_P - \delta} - m_{\max} \right) Z
							\end{equation}
							for all $t \ge t_1$. By \eqref{cond:zooplankton} and continuity, we can pick $\delta > 0$ small enough so that $\frac{e g (\epsilon_P - \delta)}{h + \epsilon_P - \delta} > m_{\max}$. If $Z(t)$ stayed arbitrarily small, $P(t)$ would move toward $K$ and $Z(t)$ would grow exponentially since $\frac{e g K}{h + K} > \frac{e g \epsilon_P}{h + \epsilon_P} > m_{\max}$. By standard uniform persistence results \cite{hutson1992permanence}, there exists a constant $\epsilon_Z > 0$ such that
							\begin{equation*}
								\liminf_{t \to \infty} Z(t) \ge \epsilon_Z > 0.
							\end{equation*}
							
							Combining these lower bounds with the upper bounds from Propositions~\ref{prop:phyto_bound}--\ref{prop:temp_bounds}, every trajectory starting in $\operatorname{int}(\mathbb{R}^3_+)$ eventually enters and remains in the compact set
							\begin{equation*}
								\mathcal{B}_0 = [T_{\min}, T_{\max}] \times [\epsilon_P, P_{\max}] \times [\epsilon_Z, Z_{\max}] \subset \operatorname{int}(\mathbb{R}^3_+).
							\end{equation*}
							Therefore, system \eqref{system} is permanent.
					\end{proof}
					
				\subsection{Existence of equilibrium points}
						
						In this section, we investigate the existence of equilibrium points of system \eqref{system}. The system admits two boundary equilibrium points, $E_1$ and $E_2$. They represent the absence of both species and the presence of phytoplankton without zooplankton, respectively. Under the condition $|T - T_{\mathrm{opt}}| < T_s$ and $Z \neq 0$, we also derive the positive interior equilibrium point $E^*(T^*, P^*, Z^*)$. The existence of these equilibrium points can be classified into two cases.
						From the zooplankton equation of system \eqref{system}, the equilibrium condition splits into two branches:
						\begin{equation*}
							Z = 0 \qquad \text{or} \qquad \frac{egP}{h+P} = m(T).
						\end{equation*}
						The first branch yields the boundary equilibrium points $E_1$ and $E_2$, whereas the second branch yields the positive interior equilibrium point $E^*$, as summarized below.
						\begin{lemma}\label{lem:lemma 2.6}
							Let $T_1 = T_b + \Lambda + \frac{Q}{\gamma}$. Then the following hold:
							\begin{enumerate}
								\item[(i)] The pure abiotic equilibrium point $E_1 = (T_1, 0, 0)$ always exists. The phytoplankton-only equilibrium point $E_2 = (T_1, K, 0)$ exists when $\mu(T_1) > 0$.
								\item[(ii)] The interior equilibrium point $E^*(T^*, P^*, Z^*)$ with $P^* > 0$ and $Z^* > 0$ exists when $Z \neq 0$ and $\frac{egP^*}{h+P^*} = m(T^*)$, where
								\begin{equation*}
									P^* = \frac{h \cdot m(T^*)}{eg - m(T^*)}
								\end{equation*}
								provided $eg > m(T^*)$, and
								\begin{equation*}
									Z^* = \frac{\mu(T^*)(h + P^*)}{g}\left(1 - \frac{P^*}{K}\right)
								\end{equation*}
								provided $P^* < K$ and $\mu(T^*) > 0$. Here $T^*$ is determined implicitly by
								\begin{equation*}
									F(T^*) = T^* - \left(T_b + \Lambda + \frac{Q}{\gamma} - a \cdot P^*(T^*)Z^*(T^*)\right) = 0.
								\end{equation*}
							\end{enumerate}
						\end{lemma}
						
						\begin{proof}
							At any equilibrium point $(T, P, Z)$ of system \eqref{system}, the right-hand sides of the governing equations vanish. Setting the $T$-equation to zero gives
							\begin{equation*}
								Q - \gamma\big(T - (T_b + \Lambda - aPZ)\big) = 0 \implies T = T_b + \Lambda + \frac{Q}{\gamma} - aPZ.
							\end{equation*}
							
							\textbf{Case (i): $Z = 0$.} Substituting $Z = 0$ into the temperature equation yields $T_1 = T_b + \Lambda + \frac{Q}{\gamma}$. The phytoplankton equation becomes $\mu(T_1) P \left(1 - \frac{P}{K}\right) = 0$, which gives $P = 0$ or $P = K$. Thus, $E_1 = (T_1, 0, 0)$ always exists, and $E_2 = (T_1, K, 0)$ exists when $\mu(T_1) > 0$.
							
							\textbf{Case (ii): $Z \neq 0$.} Dividing the zooplankton equilibrium equation by $Z$ gives $\frac{egP^*}{h+P^*} = m(T^*)$. Solving for $P^*$ when $eg > m(T^*)$ gives
							\begin{equation*}
								P^* = \frac{h \cdot m(T^*)}{eg - m(T^*)},
							\end{equation*}
							which is positive since $m(T^*) > 0$ and $eg > m(T^*)$. Next, setting the phytoplankton equation to zero for $P^* > 0$ gives
							\begin{equation*}
								\mu(T^*)\left(1 - \frac{P^*}{K}\right) - \frac{gZ^*}{h + P^*} = 0.
							\end{equation*}
							Solving for $Z^*$ yields
							\begin{equation*}
								Z^* = \frac{\mu(T^*)(h + P^*)}{g}\left(1 - \frac{P^*}{K}\right).
							\end{equation*}
							For $Z^* > 0$, we need $\mu(T^*) > 0$ and $P^* < K$. Finally, substituting $P^*(T^*)$ and $Z^*(T^*)$ into the equilibrium temperature relation gives $F(T^*) = 0$.
						\end{proof}
						
						From the $Z = 0$ branch in Lemma~\ref{lem:lemma 2.6}, zooplankton is absent when $Z = 0$. If phytoplankton growth cannot support zooplankton at $E_2$, i.e., $\frac{egK}{h+K} \le m(T_1)$, zooplankton cannot invade and establish.
						
						\subsection{Thermal Ceilings for Existence of $E^*$}
						
						For an interior coexistence equilibrium point $E^* = (T^*, P^*, Z^*)$ to exist with $P^* > 0$ and $Z^* > 0$, the equilibrium temperature $T^*$ must satisfy three limits. These come from phytoplankton thermal growth, zooplankton mortality, and the carrying-capacity bound.
						
						\begin{enumerate}
							\item \textbf{Phytoplankton thermal support:} Since $\mu(T) = 0$ for $|T - T_{\text{opt}}| \ge T_s$, positive growth requires
							\begin{equation}\label{eq:phyto_window}
								T_{\text{opt}} - T_s < T^* < T_{\text{opt}} + T_s \equiv T_{\max,p}.
							\end{equation}
							
							\item \textbf{Zooplankton survival and invasion ceilings:} From $\frac{egP^*}{h + P^*} = m(T^*)$, solving for $P^*(T^*)$ gives
							\begin{equation}\label{eq:p_star_expr}
								P^*(T^*) = \frac{h\,m(T^*)}{eg - m(T^*)},
							\end{equation}
							where $m(T) = m_0 \exp\!\big(k_Z(T - T_{\text{ref}})\big)$ with $m_0, k_Z > 0$. For $P^*(T^*) > 0$, we need $m(T^*) < eg$. Taking logarithms gives the zooplankton upper thermal limit:
							\begin{equation}\label{eq:t_max_z}
								m_0 \exp\!\big(k_Z(T^* - T_{\text{ref}})\big) < eg
								\quad \Longleftrightarrow \quad
								T^* < T_{\text{ref}} + \frac{1}{k_Z}\ln\!\left(\frac{eg}{m_0}\right) \equiv T_{\max,z}.
							\end{equation}
							For zooplankton to invade and stay positive ($Z^* > 0$) with $P^* < K$, we need $P^*(T^*) < K$. By \eqref{eq:p_star_expr}, this means $m(T^*) < \frac{egK}{h+K}$. Solving for $T^*$ gives the invasion threshold:
							\begin{equation}\label{eq:t_inv}
								m_0 \exp\!\big(k_Z(T^* - T_{\text{ref}})\big) < \frac{egK}{h+K}
								\quad \Longleftrightarrow \quad
								T^* < T_{\text{ref}} + \frac{1}{k_Z}\ln\!\left(\frac{egK}{m_0(h+K)}\right) \equiv T_{\text{inv}}.
							\end{equation}
							Since $\frac{K}{h+K} < 1$ for $h, K > 0$, it follows that $T_{\text{inv}} < T_{\max,z}$.
						\end{enumerate}
						
						Combining \eqref{eq:phyto_window} and \eqref{eq:t_inv}, the temperature window for $E^*$ is
						\begin{equation}\label{eq:temp_window_estar}
							T^* \in \big(T_{\text{opt}} - T_s, \, T_{\text{upper}}\big),
							\qquad \text{where} \qquad
							T_{\text{upper}} = \min\!\big\{T_{\text{opt}} + T_s, \, T_{\text{inv}}\big\}.
					\end{equation}
					
					\subsection{Stability analysis of equilibrium points}
						
						To analyze the local stability of the equilibrium points of system \eqref{system}, we compute the Jacobian matrix around each equilibrium point. The stability criteria for the boundary equilibrium points $E_1$ and $E_2$, and for the interior equilibrium point $E^*$, are established below.
						
						\subsubsection{Stability of the pure abiotic equilibrium point $E_1$}
						\begin{theorem}\label{thm:stab_e1}
							The pure abiotic equilibrium point $E_1 = (T_1, 0, 0)$ is always a hyperbolic saddle point, and phytoplankton can invade this equilibrium state.
						\end{theorem}
						\begin{proof}
							Evaluating the Jacobian matrix of system \eqref{system} at $E_1 = (T_1, 0, 0)$ gives
							\begin{equation*}
								J_{E_1} =
								\begin{pmatrix}
									-\gamma & 0 & 0 \\[4pt]
									0 & \mu(T_1) & 0 \\[4pt]
									0 & 0 & -m(T_1)
								\end{pmatrix}.
							\end{equation*}
							The eigenvalues are $\lambda_1 = -\gamma < 0$, $\lambda_2 = \mu(T_1) > 0$ (for $|T_1 - T_{\mathrm{opt}}| < T_s$), and $\lambda_3 = -m(T_1) < 0$. Hence, $E_1$ is a hyperbolic saddle point, unstable along $P$ and stable along $T$ and $Z$.
						\end{proof}
						
						\subsubsection{Stability of the phytoplankton-only equilibrium point $E_2$}
						
						\begin{theorem}\label{thm:stab_e2}
							Suppose $|T_1 - T_{\mathrm{opt}}| < T_s$, Then the following hold:
							\begin{enumerate}
								\item[(i)] If $\frac{egK}{h+K} < m(T_1)$, then $E_2$ is locally asymptotically stable, and zooplankton cannot invade.
								\item[(ii)] If $\frac{egK}{h+K} > m(T_1)$, then $E_2$ is unstable, and zooplankton can invade.
								\item[(iii)] At $\frac{egK}{h+K} = m(T_1)$, a transcritical bifurcation may appear at $E_2$, from which an interior equilibrium point $E^*$ can branch off.
							\end{enumerate}
						\end{theorem}
						\begin{proof}
							Evaluating the Jacobian matrix of system \eqref{system} at $E_2 = (T_1, K, 0)$ gives
							\begin{equation*}
								J_{E_2} =
								\begin{pmatrix}
									-\gamma & 0 & -\gamma a K \\[6pt]
									0 & -\mu(T_1) & -\dfrac{gK}{h+K} \\[6pt]
									0 & 0 & \dfrac{egK}{h+K} - m(T_1)
								\end{pmatrix}.
							\end{equation*}
							Its eigenvalues are $\lambda_1 = -\gamma < 0$, $\lambda_2 = -\mu(T_1) < 0$, and $\lambda_3 = \frac{egK}{h+K} - m(T_1)$. When $\frac{egK}{h+K} < m(T_1)$, all three eigenvalues have negative real parts, so $E_2$ is locally asymptotically stable. When $\frac{egK}{h+K} > m(T_1)$, $\lambda_3 > 0$, so $E_2$ is unstable. When $\frac{egK}{h+K} = m(T_1)$, $\lambda_3 = 0$ while $\lambda_1, \lambda_2 < 0$, so a transcritical bifurcation can occur at $E_2$.
						\end{proof}
						\subsubsection{Stability of the positive interior equilibrium point $E^*$}
						
						To examine the local stability of a positive interior equilibrium point $E^* = (T^*, P^*, Z^*)$, we evaluate the Jacobian matrix of system \eqref{system} at $E^*$:
						\begin{equation}\label{eq:jac_estar}
							J_{E^*} =
							\begin{pmatrix}
								-\gamma & -\gamma a Z^* & -\gamma a P^* \\[8pt]
								\mu'(T^*) P^* \left(1 - \dfrac{P^*}{K}\right) & \mu(T^*)\left(1 - \dfrac{2P^*}{K}\right) - \dfrac{g Z^* h}{(h+P^*)^2} & -\dfrac{g P^*}{h+P^*} \\[10pt]
								-m'(T^*) Z^* & \dfrac{eg Z^* h}{(h+P^*)^2} & 0
							\end{pmatrix}.
						\end{equation}
						The characteristic equation corresponding to $J_{E^*}$ is
						\begin{equation}\label{eq:char_poly}
							\lambda^3 + a_1 \lambda^2 + a_2 \lambda + a_3 = 0,
						\end{equation}
						where the coefficients are given by
						\begin{align*}
							a_1 &= \gamma - \mu(T^*)\left(1 - \frac{2P^*}{K}\right) + \frac{g Z^* h}{(h+P^*)^2}, \\[6pt]
							a_2 &= \frac{h e g^2 P^* Z^*}{(h+P^*)^3} - \gamma a m'(T^*) Z^* P^* - \gamma\left[\mu(T^*)\left(1 - \frac{2P^*}{K}\right) - \frac{g Z^* h}{(h+P^*)^2}\right] \\
							&\quad + \gamma a \mu'(T^*) Z^* P^* \left(1 - \frac{P^*}{K}\right), \\[6pt]
							a_3 &= \left(\frac{e g h Z^*}{(h+P^*)^2}\right)(-\gamma)\left(-\frac{g P^*}{h+P^*}\right) - \left(\frac{e g h Z^*}{(h+P^*)^2}\right)(-\gamma a P^*)\left[\mu'(T^*) P^* \left(1 - \frac{P^*}{K}\right)\right] \\
							&\quad - \big(-m'(T^*) Z^*\big)(-\gamma a Z^*)\left(-\frac{g P^*}{h+P^*}\right) + \big(-m'(T^*) Z^*\big)(-\gamma a P^*)\left[\mu(T^*)\left(1 - \frac{2P^*}{K}\right) - \frac{g Z^* h}{(h+P^*)^2}\right].
						\end{align*}
						By the Routh--Hurwitz criterion \cite{ahmad1999theory}, all roots of \eqref{eq:char_poly} have strictly negative real parts if and only if
						\begin{equation}\label{eq:rh_cond}
							a_1 > 0, \qquad a_2 > 0, \qquad a_3 > 0, \qquad \text{and} \qquad a_1 a_2 - a_3 > 0.
						\end{equation}
						\begin{theorem}\label{thm:stab_estar}
							The interior equilibrium point $E^*$ is locally asymptotically stable if condition \eqref{eq:rh_cond} is satisfied.
						\end{theorem}
						\subsection{Thermal Effect on $a_3$ and Feedback Loop}
						
						Since $P^* < K$ at any positive interior equilibrium point $E^*$, the factor $\left(1 - \frac{P^*}{K}\right)$ is strictly positive. Hence, the sign of the thermal growth-feedback term in $a_3$,
						\begin{equation*}
							\left(\frac{e g h Z^*}{(h+P^*)^2}\right) \gamma a P^{*2} \mu'(T^*) \left(1 - \frac{P^*}{K}\right),
						\end{equation*}
						is governed entirely by $\mu'(T^*)$. This divides the thermal response into two distinct regimes:
						
						\begin{itemize}
							\item \emph{Sub-optimal thermal regime ($T^* < T_{\mathrm{opt}}$, so $\mu'(T^*) > 0$):} This regime induces a \textbf{negative feedback loop}. A small rise in temperature increases phytoplankton growth, which strengthens biogenic cooling ($-aPZ$) and pulls temperature back toward equilibrium. Consequently, this term contributes positively to $a_3$ and promotes the local stability of $E^*$.
							
							\item \emph{Supra-optimal thermal regime ($T^* > T_{\mathrm{opt}}$, so $\mu'(T^*) < 0$):} Here, a \textbf{positive feedback loop} is triggered. Warming suppresses phytoplankton growth, which weakens biogenic cooling and allows sea surface temperature to rise even further. As a result, this term contributes negatively to $a_3$.
						\end{itemize}
						
						When $T^*$ increases sufficiently beyond $T_{\mathrm{opt}}$, this negative contribution can grow strong enough to outweigh the stabilizing terms in $a_3$, pushing $a_3 \le 0$. At that threshold, the Routh--Hurwitz condition \eqref{eq:rh_cond} is violated, and the interior equilibrium point $E^*$ loses its local asymptotic stability.
						\subsection{Hopf bifurcation}
						We now examine when $E^*$ loses stability via a Hopf bifurcation as the half-saturation parameter $h$ varies. Define
						\begin{equation}\label{eq:phi_h}
							\phi(h) = a_1(h) a_2(h) - a_3(h).
						\end{equation}
						Suppose there exists a critical value $h^* > 0$ such that $a_1(h^*) > 0$, $a_2(h^*) > 0$, $a_3(h^*) > 0$, and $\phi(h^*) = 0$. At $h = h^*$, \eqref{eq:char_poly} admits a pair of purely imaginary eigenvalues $\pm i\omega$ with $\omega = \sqrt{a_2(h^*)} = \sqrt{a_3(h^*)/a_1(h^*)} > 0$, together with a negative real eigenvalue $\lambda_r(h^*) = -a_1(h^*) < 0$.
						
						For $h$ sufficiently close to $h^*$, let the complex conjugate roots be $\lambda(h) = \rho(h) \pm i\omega(h)$ with $\rho(h^*) = 0$ and $\omega(h^*) = \omega$. Substituting $\lambda(h) = \rho(h) + i\omega(h)$ into \eqref{eq:char_poly} and differentiating with respect to $h$ at $h = h^*$ gives the transversality condition:
						\begin{equation}\label{eq:transversality}
							\left.\frac{d\rho(h)}{dh}\right|_{h=h^*} \neq 0
						\end{equation}
						whenever $\phi'(h^*) \neq 0$ (and the denominator from differentiating the characteristic relation is nonzero). By the Hopf bifurcation theorem \cite{perko2001differential}, a periodic orbit bifurcates from $E^*$ as $h$ crosses $h^*$.
						
						\begin{theorem}\label{thm:hopf}
							Suppose system \eqref{system} admits a positive interior equilibrium point $E^*$. If there exists $h^* > 0$ such that $a_1(h^*) > 0$, $a_2(h^*) > 0$, $a_3(h^*) > 0$, $\phi(h^*) = 0$, and $\phi'(h^*) \neq 0$, then system \eqref{system} undergoes a Hopf bifurcation at $E^*$ when $h$ passes through $h^*$, giving rise to a periodic solution near $E^*$.
						\end{theorem}

\begin{figure}[H]
						\centering
						\begin{subfigure}{0.48\textwidth}
							\centering
							\includegraphics[width=7cm,height=6cm]{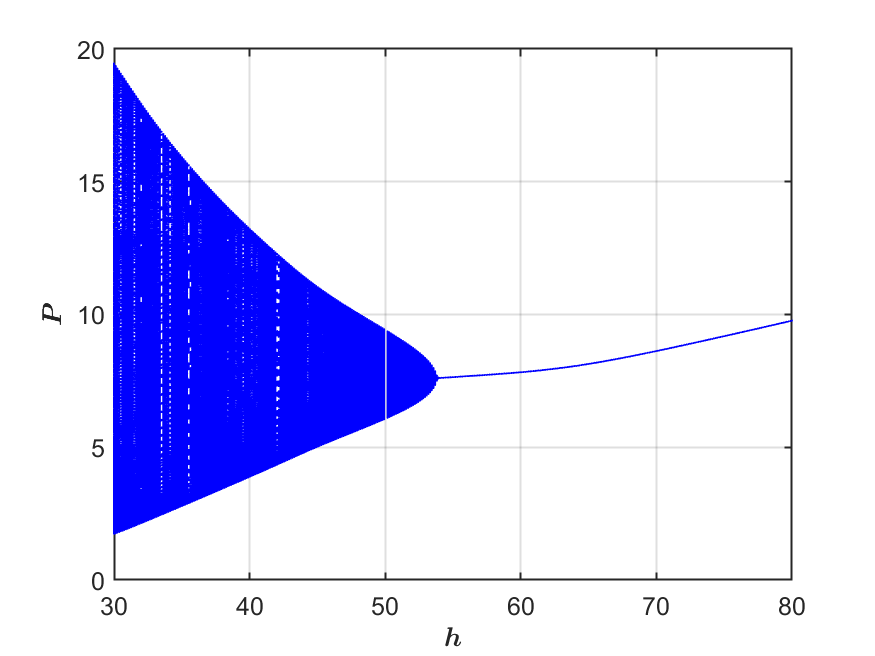}
							\caption{}
							\label{fig:hopf_p}
						\end{subfigure}
						\hfill
						\begin{subfigure}{0.48\textwidth}
							\centering
							\includegraphics[width=7cm,height=6cm]{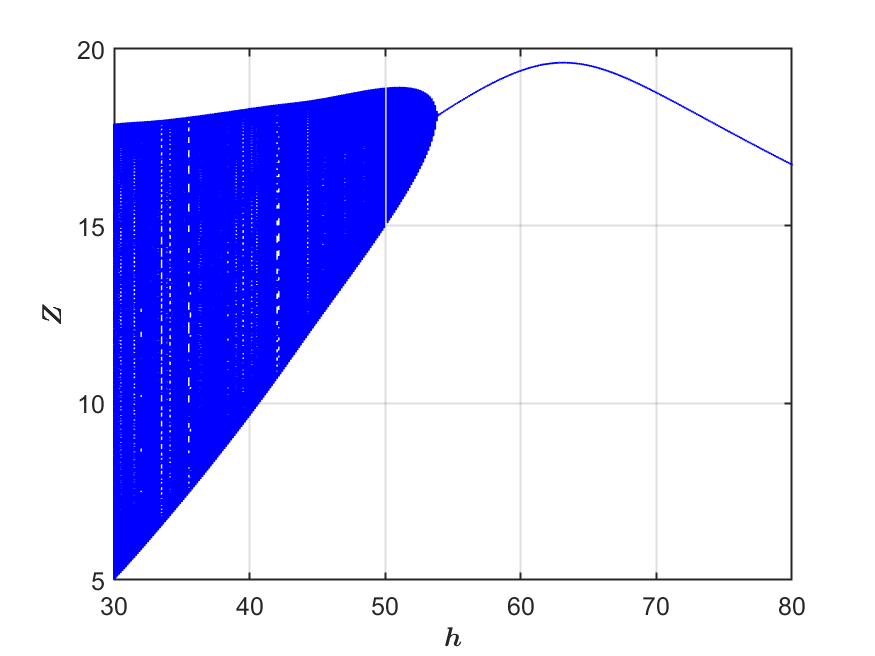}
							\caption{}
							\label{fig:hopf_z}
						\end{subfigure}
						\caption{Hopf bifurcation diagrams for (a) phytoplankton ($P$) and (b) zooplankton population ($Z$) with respect
							to the bifurcation parameter $h$. All other
							parametric values are given in Table~\ref{tab:system_parameters}.}
						\label{fig:hopf}
					\end{figure}

				To numerically verify the occurrence of a Hopf bifurcation with respect to the half-saturation constant $h$, we consider the parametric values given in Table~\ref{tab:system_parameters}. The critical value of the bifurcation parameter is found to be $h^*=53.7904$, at which the system~(\ref{system}) admits an interior equilibrium point $E^*=(T^{*},P^{*},Z^{*})=(280.8900,\,7.6017,\,18.1011)$. Evaluation of the Routh-Hurwitz coefficients at this equilibrium yields $a_1 \approx 1.011449$, $a_2 \approx 0.014432$, and $ a_3 \approx 0.014597$. Thus, $a_1>0$, $a_3>0$ and $a_1a_2-a_3 \approx0$, confirming that $\phi(h^*)=0$. The transversality condition is also satisfied, since $\left.\frac{d\phi(h)}{dh}\right|_{h=h^{*}} = 0.005178 \neq 0$. Therefore, all the conditions of Theorem~\ref{thm:hopf} are satisfied, confirming the occurrence of a Hopf bifurcation at $h=h^*=53.7904$. The corresponding transition in the dynamical behavior of the system as $h$ passes through this critical value is illustrated in Figure \ref{fig:hopf}. The bifurcation diagram of the phytoplankton population ($P$) is presented in Figure \ref{fig:hopf_p}, whereas Figure \ref{fig:hopf_z} shows the corresponding bifurcation diagram for the zooplankton population. For $h<h^*$, both the populations exhibit sustained oscillatory dynamics. At $h=h^*=53.7904$, the system undergoes a Hopf bifurcation. Beyond this critical value, both populations settle down to a constant value, indicating the transition from oscillatory behavior to a stable coexistence state. Thus, the two bifurcation diagrams demonstrate a clear qualitative change in the system dynamics induced by variation in the parameter $h$, which represents the half-saturation constant associated with the grazing response of zooplankton. A smaller value of $h$ allows the grazing rate to approach its maximum more rapidly with increasing phytoplankton abundance. The large-amplitude oscillations observed for smaller $h$ therefore indicate that strong grazing interactions can destabilize the phytoplankton-zooplankton coexistence and generate persistent population fluctuations. Such oscillations imply alternating periods of high phytoplankton availability followed by enhanced zooplankton growth and subsequent reduction of the phytoplankton population. As $h$ increases, the grazing response becomes less efficient at a given phytoplankton density. For $h>h^*$, the system settles at a stable equilibrium. A larger half-saturation constant thus favors a steady and more resilient coexistence, while a smaller one promotes large cycles that threaten the persistence of the plankton community.
					
					\begin{theorem}\label{thm:transcritical}
						The system \eqref{system} undergoes a transcritical bifurcation when the system parameters satisfy the condition $e=e_{tc}=\frac{m(T_1)(h+K)}{Kg}. $
					\end{theorem}
					\begin{proof} Here, we also use Sotomayor’s theorem \cite{perko2001differential} to verify the transversality condition for transcritical
						bifurcation. If $e=e_{tc}=\frac{{m(T_1)}(h+K)}{Kg} $, it can easily be verified that $\det{[J_{E_{2}}]}=0$ and hence the Jacobian matrix $J_{E_{2}}$
						has a zero  eigenvalue. Let V and W be the two eigenvectors corresponding to the zero eigenvalue of the
						matrices $J_{E_{2}}$ and $J_{E_{2}}^T$, respectively and they are given by
						\[
						V =
						\begin{pmatrix}
							v_1\\
							v_2\\
							v_3
						\end{pmatrix}
						=
						\begin{pmatrix}
							-aK
							\\[12pt]
							-\dfrac{g K}{(h+K)\mu (T_1)}
							\\[12pt]
							1
						\end{pmatrix},\quad
						W =
						\begin{pmatrix}
							w_1\\
							w_2\\
							w_3
						\end{pmatrix}
						=
						\begin{pmatrix}
							0\\0\\1
						\end{pmatrix}.
						\]
						Furthermore, we can obtain
						\[
						F_e(E_2;e_{tc})=
						\begin{pmatrix}
							0\\
							0\\
							\frac{gPZ}{h+P}
						\end{pmatrix}_{(E_2;e_{tc})}
						=
						\begin{pmatrix}
							0\\0\\0
						\end{pmatrix},
						\]

						\[
						DF_e(E_2;e_{tc}) V
						=
						\begin{pmatrix}
							0&0&0\\0&0&0\\
							0&\frac{ghZ}{(h+P)^2}&\frac{gP}{h+P}
						\end{pmatrix}
						\begin{pmatrix}
							v_1\\
							v_2\\
							v_3
						\end{pmatrix}_{((E_2;e_{tc})}=\begin{pmatrix}
							0\\0\\
							\frac{v_2hgZ}{(h+P)^2}+\frac{v_3gP}{h+P}
						\end{pmatrix}_{((E_2;e_{tc})}=
						\begin{pmatrix}
							0\\0\\
							\frac{gK}{h+K}
						\end{pmatrix},
						\] and\\
						$D^2F(E_2;e_{tc}) (V,V)=$
						\[
						\resizebox{\textwidth}{!}{$
							\begin{pmatrix}
								\frac{\partial^2 f_1}{\partial T^2} v_1 v_1 + \frac{\partial^2 f_1}{\partial T \partial P} v_1 v_2 + \frac{\partial^2 f_1}{\partial T \partial Z} v_1 v_3 + \frac{\partial^2 f_1}{\partial P \partial T} v_2 v_1 + \frac{\partial^2 f_1}{\partial P^2} v_2 v_2 + \frac{\partial^2 f_1}{\partial P \partial Z} v_2 v_3 + \frac{\partial^2 f_1}{\partial Z \partial T} v_3 v_1 + \frac{\partial^2 f_1}{\partial Z \partial P} v_3 v_2 + \frac{\partial^2 f_1}{\partial Z^2} v_3 v_3 \\[12pt]
								\frac{\partial^2 f_2}{\partial T^2} v_1 v_1 + \frac{\partial^2 f_2}{\partial T \partial P} v_1 v_2 + \frac{\partial^2 f_2}{\partial T \partial Z} v_1 v_3 + \frac{\partial^2 f_2}{\partial P \partial T} v_2 v_1 + \frac{\partial^2 f_2}{\partial P^2} v_2 v_2 + \frac{\partial^2 f_2}{\partial P \partial Z} v_2 v_3 + \frac{\partial^2 f_2}{\partial Z \partial T} v_3 v_1 + \frac{\partial^2 f_2}{\partial Z \partial P} v_3 v_2 + \frac{\partial^2 f_2}{\partial Z^2} v_3 v_3 \\[12pt]
								\frac{\partial^2 f_3}{\partial T^2} v_1 v_1 + \frac{\partial^2 f_3}{\partial T \partial P} v_1 v_2 + \frac{\partial^2 f_3}{\partial T \partial Z} v_1 v_3 + \frac{\partial^2 f_3}{\partial P \partial T} v_2 v_1 + \frac{\partial^2 f_3}{\partial P^2} v_2 v_2 + \frac{\partial^2 f_3}{\partial P \partial Z} v_2 v_3 + \frac{\partial^2 f_3}{\partial Z \partial T} v_3 v_1 + \frac{\partial^2 f_3}{\partial Z \partial P} v_3 v_2 + \frac{\partial^2 f_3}{\partial Z^2} v_3 v_3 
							\end{pmatrix}_{(E_2;e_{tc})}$}
						\]
						\[
						=\begin{pmatrix}
							-\frac{2a r g K}{(h+K)\mu(T_1)} \\[12pt]
							-\frac{2\mu'(T_1)a^2K^2g}{(h+K)\mu(T_1)} - \frac{2\mu(T_1) }{K} + \frac{2 g^2 hK}{(h+K)^3 \mu(T_1)}\\[12pt]
							2aKm'(T_1)-\frac{2e_{tc}g^2hK}{(h+K)^3\mu(T_1)}
						\end{pmatrix}.\]
						Thus, we have
						\small
						\[
						\resizebox{\textwidth}{!}{$
							w^TF_e(E_2;e_{tc})=0,\quad
							w^T[DF_e(E_2;e_{tc}) V]=\frac{gK}{h+K}\neq0, \quad
							w^T[D^2F(E_2;e_{tc}) (V,V)]\neq0,
							\text{if}\,
							2aKm'(T_1)-\frac{2e_{tc}g^2hK}{(h+K)^3\mu(T_1)}\neq0.
							$}
						\]
					\end{proof}
					
\begin{figure}[H]
						\centering
						\includegraphics[width=12cm,height=7cm]{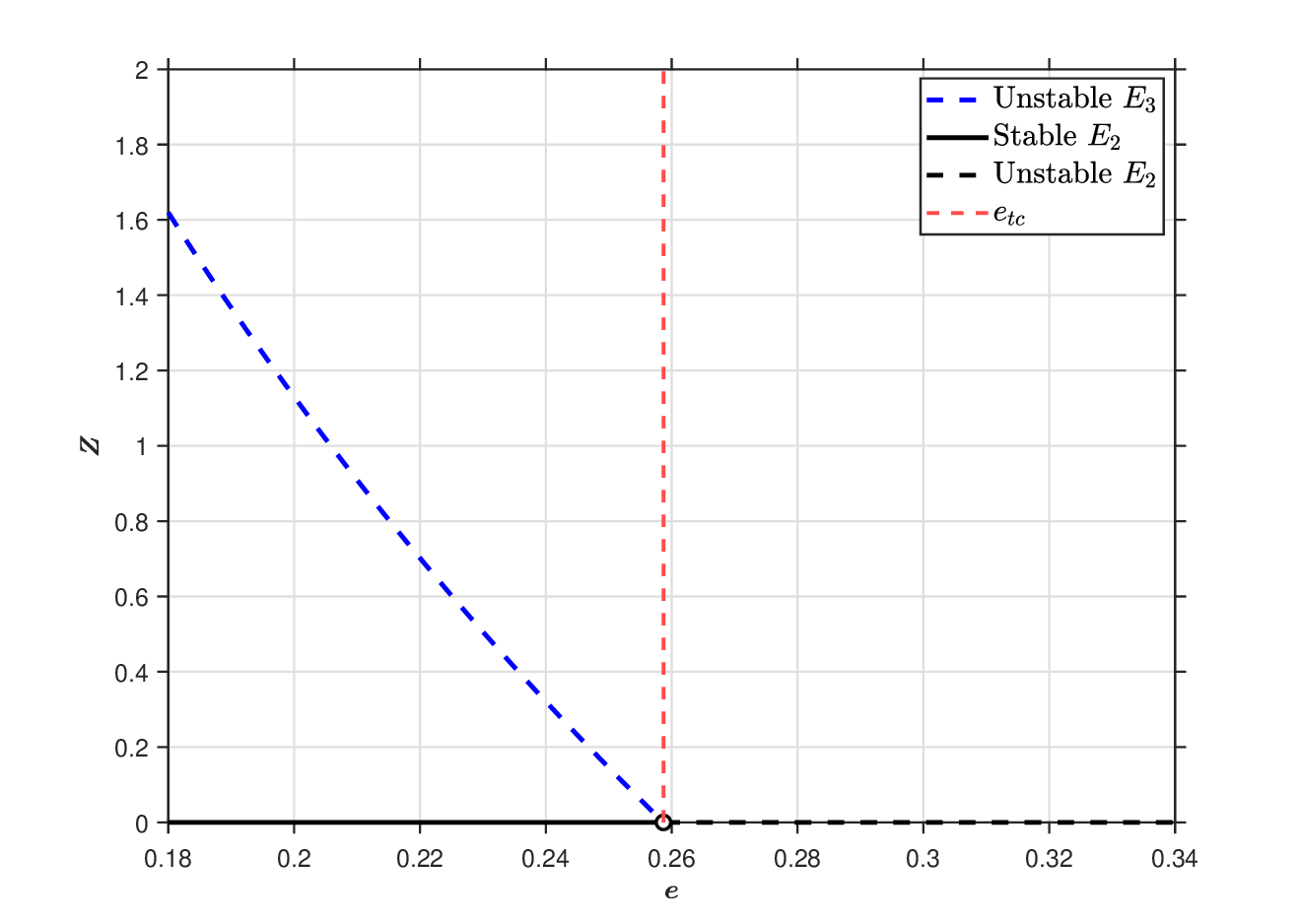}
						\caption{Transcritical bifurcation diagram of model system~(\ref{system}) with respect to the assimilation efficiency $e$. All other parametric values are given in Table~\ref{tab:system_parameters}.}
						\label{fig:transcritical}
					\end{figure}

				Figure \ref{fig:transcritical} represents the transcritical bifurcation diagram with the assimilation efficiency $e$ taken as the
						bifurcation parameter and all other parameters are fixed at the values given in Table~\ref{tab:system_parameters}. The critical value obtained from the analytical condition in Theorem~\ref{thm:transcritical} is calculated at $e_{tc}\approx0.2587$. For $e<e_{tc}$, the boundary equilibrium point $E_2 (T_1,K,0)$ is stable, as indicated by the solid black branch, whereas the interior equilibrium point $E^*$ is unstable in this range, as indicated by the dashed blue branch. As the value of the parameter $e$ increases, the zooplankton biomass associated with $E^*$ decreases continuously and approaches zero, causing the interior equilibrium point $E^*$ coalesces with the boundary equilibrium point $E_2$ at $e=e_{tc}$. At this critical value, the two equilibria exchange their stability. For $e>e_{tc}$, the boundary equilibrium point becomes unstable, as represented by the dashed black branch. Biologically, the transcritical bifurcation indicates that assimilation efficiency plays a critical role in determining whether zooplankton can persist in the aquatic community. For $e<e_{tc}$, the effective biomass conversion from consumed phytoplankton is insufficient to balance the thermal mortality $m(T_1)$ of zooplankton, making the phytoplankton-only state locally stable. At $e=e_{tc}$, the boundary and positive equilibrium branches meet. Increasing $e$ beyond this threshold makes the zooplankton-free equilibrium point unstable. Hence, the assimilation efficiency acts as an important ecological control parameter governing the persistence and stability of the zooplankton population and, consequently, the structure of the phytoplankton-zooplankton community.
					
					\subsection{Fold Condition and Hysteresis Criteria}
					
					Recall from \eqref{eq:temp_window_estar} that the positive interior equilibrium point $E^*$ can exist only within the admissible thermal interval $(T_{\mathrm{opt}} - T_s, \, T_{\mathrm{upper}})$, where $T_{\mathrm{upper}} = \min\{T_{\mathrm{opt}} + T_s, \, T_{\mathrm{inv}}\}$. Outside this interval, either phytoplankton growth vanishes or zooplankton density drops to zero, so the biogenic cooling product satisfies $\Phi(T) = Z^*(T)P^*(T) = 0$.
					
					Within $(T_{\mathrm{opt}} - T_s, \, T_{\mathrm{upper}})$, the equilibrium temperature relation
					\begin{equation}\label{eq:temp_phi_relation}
						T^* = T_b + \Lambda + \frac{Q}{\gamma} - a\,\Phi(T^*)
					\end{equation}
					involves the cooling product
					\begin{equation}\label{eq:phi_def}
						\Phi(T) = P^*(T)\,\frac{\mu(T)}{g}\big(h + P^*(T)\big)\left(1 - \frac{P^*(T)}{K}\right) = \frac{\mu(T)}{g}\,\psi\!\big(P^*(T)\big),
					\end{equation}
					where we define the cubic polynomial
					\begin{equation}\label{eq:psi_def}
						\psi(P) = P(h + P)\left(1 - \frac{P}{K}\right) = hP + \left(1 - \frac{h}{K}\right)P^2 - \frac{1}{K}P^3.
					\end{equation}
					
					Differentiating \eqref{eq:phi_def} with respect to $T$ gives
					\begin{equation}\label{eq:phi_prime_general}
						\Phi'(T) = \frac{\mu'(T)}{g}\,\psi\!\big(P^*(T)\big) + \frac{\mu(T)}{g}\,\psi'\!\big(P^*(T)\big)\,\frac{dP^*}{dT},
					\end{equation}
					where
					\begin{align}
						\mu'(T) &= -\frac{2\sigma^{2}(T - T_{\mathrm{opt}})}{\big[T_s^2 - (T - T_{\mathrm{opt}})^2\big]^2}\,\mu(T), \qquad |T - T_{\mathrm{opt}}| < T_s, \label{eq:mu_prime} \\
						\psi'(P) &= h + 2\left(1 - \frac{h}{K}\right)P - \frac{3}{K}P^2, \label{eq:psi_prime} \\
						\frac{dP^*}{dT} &= \frac{eghk_Z m(T)}{\big(eg - m(T)\big)^2} = \frac{k_Z}{egh}\,P^*(T)\big(h + P^*(T)\big)^2 > 0. \label{eq:dP_dT}
					\end{align}
					
					Substituting \eqref{eq:mu_prime}--\eqref{eq:dP_dT} into \eqref{eq:phi_prime_general} yields
					\begin{align}\label{eq:phi_prime_explicit}
						\Phi'(T) &= \frac{\mu(T)}{g}\Bigg[
						-\frac{2\sigma^{2}(T - T_{\mathrm{opt}})}{\big[T_s^2 - (T - T_{\mathrm{opt}})^2\big]^2}\,P^*(T)\big(h + P^*(T)\big)\left(1 - \frac{P^*(T)}{K}\right) \nonumber \\
						&\qquad\qquad + \left(h + 2\left(1 - \frac{h}{K}\right)P^*(T) - \frac{3}{K}\big(P^*(T)\big)^2\right)\frac{k_Z}{egh}\,P^*(T)\big(h + P^*(T)\big)^2
						\Bigg].
					\end{align}
					In the supra-optimal region $T \in (T_{\mathrm{opt}}, T_{\mathrm{upper}})$, the first bracketed term is strictly negative since $T - T_{\mathrm{opt}} > 0$. As $T$ approaches $T_{\mathrm{upper}}$ from below, this negative term dominates the second term (while still vanishing smoothly at the boundary $T_{\mathrm{opt}} + T_s$ because of the bump factor $\mu(T)$). Hence, $-\Phi'(T)$ attains a finite, strictly positive maximum in $(T_{\mathrm{opt}}, T_{\mathrm{upper}})$.
					
					Rewriting \eqref{eq:temp_phi_relation} to express external thermal forcing $Q$ as a parametric function of interior equilibrium temperature $T$ gives
					\begin{equation}\label{eq:Q_int_param}
						Q_{\mathrm{int}}(T) = \gamma\big[T - (T_b + \Lambda) + a\,\Phi(T)\big].
					\end{equation}
					Differentiating \eqref{eq:Q_int_param} with respect to $T$ yields
					\begin{equation}\label{eq:dQ_dT}
						\frac{dQ_{\mathrm{int}}}{dT} = \gamma\big[1 + a\,\Phi'(T)\big].
					\end{equation}
					
					A fold bifurcation occurs at a turning point $T = T_{\mathrm{fold}}$ where $\frac{dQ_{\mathrm{int}}}{dT} = 0$, i.e.,
					\begin{equation}\label{eq:fold_condition}
						1 + a\,\Phi'(T_{\mathrm{fold}}) = 0 \quad \Longleftrightarrow \quad -\Phi'(T_{\mathrm{fold}}) = \frac{1}{a}.
					\end{equation}
					Define the maximum negative slope of $\Phi(T)$ over the supra-optimal coexistence window:
					\begin{equation}\label{eq:M_slope}
						M_{\mathrm{slope}} = \max_{T \in (T_{\mathrm{opt}},\, T_{\mathrm{upper}})} \big[-\Phi'(T)\big] > 0.
					\end{equation}
					
					\begin{itemize}
						\item \textbf{No-fold regime ($a < 1/M_{\mathrm{slope}}$):} Then $1 + a\,\Phi'(T) > 0$ throughout $(T_{\mathrm{opt}}, T_{\mathrm{upper}})$, so $Q_{\mathrm{int}}(T)$ is strictly increasing and single-valued with no fold points or hysteresis.
						\item \textbf{Fold regime ($a > 1/M_{\mathrm{slope}}$):} Then $1 + a\,\Phi'(T)$ crosses zero at two fold temperatures inside $(T_{\mathrm{opt}}, T_{\mathrm{upper}})$:
						\begin{equation}\label{eq:two_folds}
							T_{\mathrm{opt}} < \underbrace{T_{\mathrm{fold},1}}_{\text{local max of } Q_{\mathrm{int}}} < \underbrace{T_{\mathrm{fold},2}}_{\text{local min of } Q_{\mathrm{int}}} < T_{\mathrm{upper}}.
						\end{equation}
					\end{itemize}
					
					\begin{lemma}\label{lem:hysteresis_conditions}
						Assume thermally viable invasion at $T_{\mathrm{opt}}$, and set $Q_{\mathrm{col}} = Q_{\mathrm{int}}(T_{\mathrm{fold},1})$ and $Q_{\mathrm{rec}} = \gamma\big[T_{\mathrm{upper}} - (T_b + \Lambda)\big]$. Then the following hold:
						\begin{enumerate}
							\item[(i)] \textbf{Fold existence condition:} If the biothermal cooling coupling satisfies
							\begin{equation}\label{eq:coupling_threshold}
								a > \frac{1}{\displaystyle \max_{T \in (T_{\mathrm{opt}},\, T_{\mathrm{upper}})} \big(-\Phi'(T)\big)},
							\end{equation}
							then $Q_{\mathrm{int}}(T)$ admits a local maximum at $T_{\mathrm{fold},1} \in (T_{\mathrm{opt}}, T_{\mathrm{upper}})$, defining the forward collapse threshold $Q_{\mathrm{col}} = Q_{\mathrm{int}}(T_{\mathrm{fold},1})$.
							\item[(ii)] \textbf{Positive hysteresis width (overhang condition):} Whenever $T_{\mathrm{fold},1}$ exists, $Q_{\mathrm{col}} > Q_{\mathrm{rec}}$ holds if and only if
							\begin{equation}\label{eq:overhang_condition}
								a\,\Phi(T_{\mathrm{fold},1}) > T_{\mathrm{upper}} - T_{\mathrm{fold},1},
							\end{equation}
							yielding a strictly positive hysteresis width $\Delta Q_{\mathrm{hyst}} = Q_{\mathrm{col}} - Q_{\mathrm{rec}} > 0$.
						\end{enumerate}
					\end{lemma}
					
					\begin{theorem}\label{thm:hysteresis}
						Assume thermally viable invasion at $T_{\mathrm{opt}}$, and let $Q_{\mathrm{col}} = Q_{\mathrm{int}}(T_{\mathrm{fold},1})$ and $Q_{\mathrm{rec}} = \gamma\big[T_{\mathrm{upper}} - (T_b + \Lambda)\big]$. If conditions \eqref{eq:coupling_threshold} and \eqref{eq:overhang_condition} are satisfied, then $\Delta Q_{\mathrm{hyst}} = Q_{\mathrm{col}} - Q_{\mathrm{rec}} > 0$ and the system is bistable for all $Q \in (Q_{\mathrm{rec}}, Q_{\mathrm{col}})$.
					\end{theorem}
					
					Within this bistable interval $Q \in (Q_{\mathrm{rec}}, Q_{\mathrm{col}})$, the system exhibits a hysteresis loop: increasing $Q$ past $Q_{\mathrm{col}}$ drives a transition to the hot state, whereas returning to the coexistence branch requires lowering $Q$ below $Q_{\mathrm{rec}}$.
					
					\subsubsection*{Biological Interpretation}
					
					When the cooling coupling $a$ is small ($a < 1/M_{\mathrm{slope}}$), the system responds smoothly to changes in heat forcing $Q$. Biogenic cooling decreases gradually, so there is no sudden jump or hysteresis.
					
					When $a$ is large enough ($a > 1/M_{\mathrm{slope}}$) and the overhang condition holds, two stable states exist for $Q \in (Q_{\mathrm{rec}}, Q_{\mathrm{col}})$. On the cool coexistence branch, plankton provide strong cooling ($a\Phi$) that keeps sea surface temperature moderate. Once $Q$ rises above $Q_{\mathrm{col}}$, warming above $T_{\mathrm{opt}}$ reduces phytoplankton growth and weakens this cooling. Temperature then rises quickly past $T_{\mathrm{upper}}$, and the coexistence state collapses.
					
					After collapse, biogenic cooling is lost. Lowering $Q$ just below $Q_{\mathrm{col}}$ does not immediately bring plankton back. Heat forcing must fall all the way below $Q_{\mathrm{rec}}$ before temperature cools enough for the coexistence state to return.
				
					\section{Curve fitting}\label{Sec5}
\begin{figure}[H]
						\centering
						
						\begin{minipage}[c]{0.45\textwidth}
							\centering
							\includegraphics[width=\linewidth]{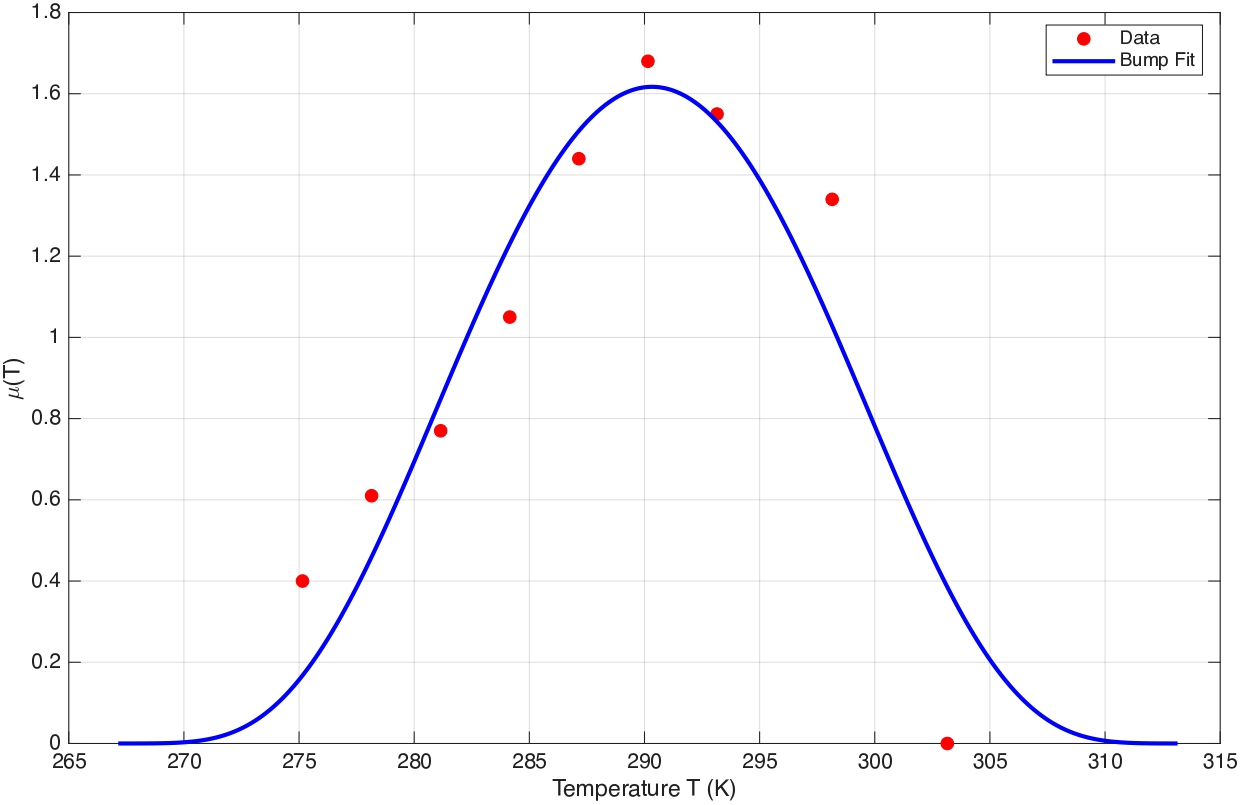}
							\caption{Least-squares curve fit of the compactly supported bump function.}
							\label{fig:bump_fit}
						\end{minipage}
						\hfill
						\begin{minipage}[c]{0.52\textwidth}
							\centering
							
							\small
							\begin{tabular}{l c c l}
								\toprule
								\textbf{Symbol} & \textbf{Value} & 
								\textbf{Reference}\\
								\midrule
								$\mu_0$ & 250.8570  & Estimated\\
								$\sigma$ & 61.20935  & Estimated\\
								$T_s$ & 27.2532 k  & Estimated\\
								$T_{\mathrm{opt}}$ & 290.3274(17.18) K($^\circ$C) & Estimated\\
								\midrule
								SSE & 0.3703173  & Estimated\\
								\bottomrule
							\end{tabular}
							\captionof{table}{Estimated parameter values and error metric.}
							\label{tab:fitted_parameters}
						\end{minipage}
						
					\end{figure}

					we estimated the values of data using the least-squares fitting method. The estimation was performed using the data set of phytoplankton (Asterionella formosa). The data set was obtained from \cite{butterwick2005diversity}. The resulting fit is illustrated in Fig.~\ref{fig:bump_fit}, while the calibrated bump parameters and fixed model constants are listed in Table~\ref{tab:fitted_parameters}. The resulting fitted curve captures the characteristic non-monotonic temperature response of phytoplankton growth, exhibiting an increase towards the optimal temperature followed by a decline under increasingly unfavourable thermal conditions. Moreover, the compact-support property ensures that the growth rate becomes exactly zero outside the prescribed thermal interval, providing a smooth representation of the physiological temperature limitations of phytoplankton. The fitting procedure was implemented in MATLAB using the inbuilt fminsearch function with the interior-point algorithm to minimize the sum of squared differences between estimated and model-predicted data. The goodness of fit is evaluated using the sum of squared errors (SSE), which is found to be \(0.3703173\). These estimated parameters provide a quantitative basis for incorporating temperature-dependent phytoplankton growth into the proposed mathematical model.
						\section{Numerical simulations}\label{sec4}
					To complement the analytical results and provide a clearer understanding of the dynamical behavior of the proposed model system~(\ref{system}), we perform a series of numerical simulations in this section. The simulations are carried out using the parametric values listed in Table~\ref{tab:system_parameters}. We first examine the temperature dependence of the phytoplankton growth rate $\mu(T)$ and the zooplankton mortality rate $m(T)$ to illustrate how temperature influences the biological processes incorporated into the model. Next, time series simulations are used to investigate the temporal evolution of the phytoplankton and zooplankton populations. The corresponding phase portraits are presented to provide a geometric representation of the system dynamics. Finally, two-parameter bifurcation diagrams are constructed to examine the combined effects of selected parameters and to identify regions corresponding to distinct dynamical regimes.
					
\begin{figure}[H]
					\centering
					\includegraphics[width=10cm,height=7cm]{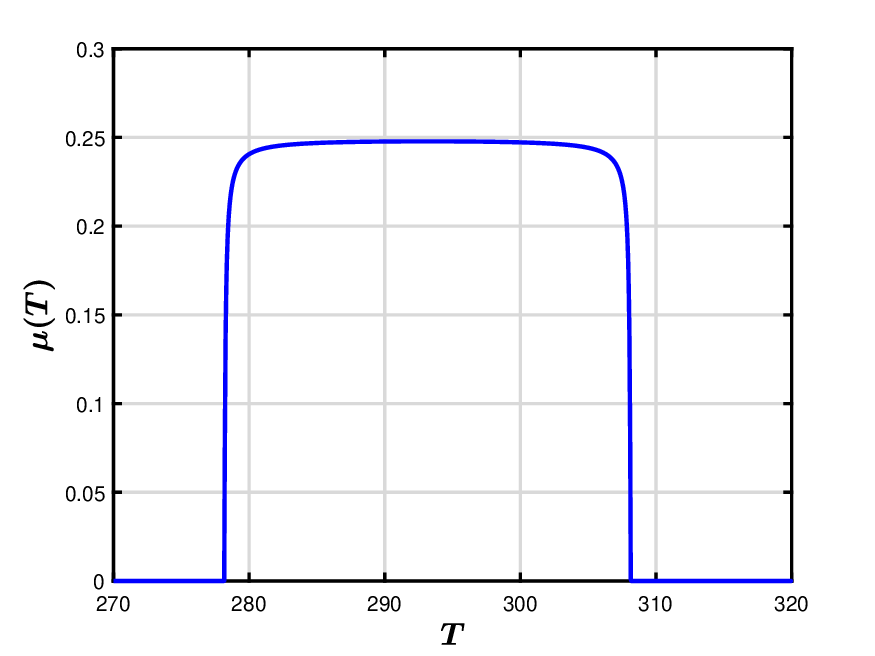}
					\caption{Variation of the temperature-dependent phytoplankton growth rate $\mu(T)$ with temperature $T$.}
					\label{fig:mu_vs_T}
				\end{figure}

				Figure \ref{fig:mu_vs_T} shows the phytoplankton growth rate $\mu(T)$ as a function of the surface
						temperature $T$. According to the model formulation, $\mu(T)=0$ when $|T-T_{\mathrm{opt}}|\geq T_s$, whereas phytoplankton growth is positive within the thermal range $|T-T_{\mathrm{opt}}|<T_s$. For the parameter values $T_{\mathrm{opt}}=293.15$ K and $T_s=15$ K, the condition $\mu(T)=0$ corresponds to $T\leq278.15$ K or $T\geq308.15$ K. Within the interval $278.15<T<308.15$ K, the growth rate increases rapidly and approaches its maximum value. In the intermediate temperature range of approximately $280-305$K, $\mu(T)$ remains close to its maximum, indicating conditions favorable for phytoplankton proliferation. As the temperature approaches the upper thermal threshold, the growth rate decreases sharply and eventually becomes zero beyond this range.
					
				\textbf{Biological explanation:} From a biological perspective, this temperature-dependent response reflects the strong influence of thermal conditions on phytoplankton productivity. Temperatures outside the favorable range impose physiological constraints that can suppress phytoplankton growth, whereas temperatures within the optimal range promote higher biomass production.
				
\begin{figure}[H]
					\centering
					\includegraphics[width=10cm,height=7cm]{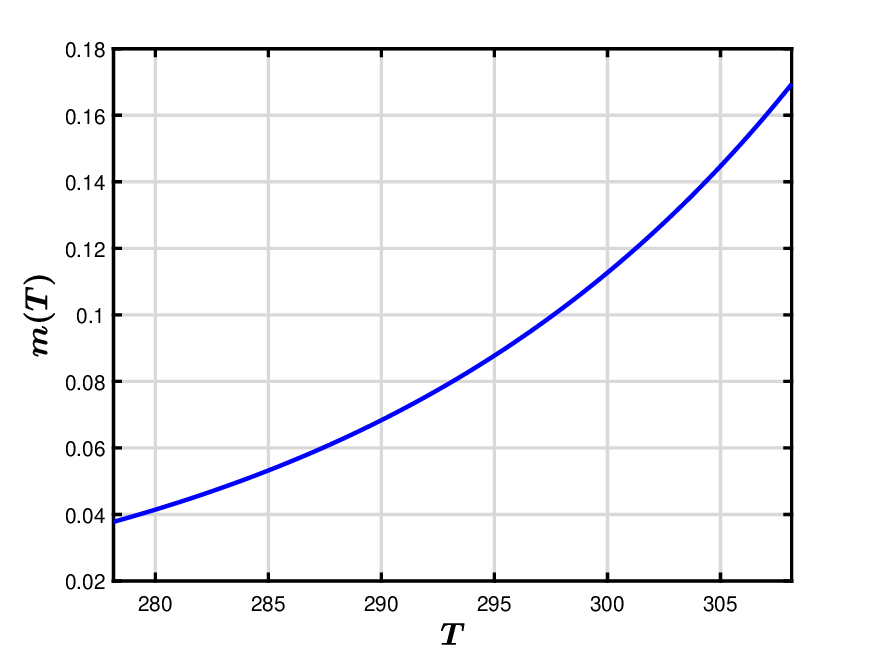}
					\caption{Variation of the temperature-dependent zooplankton mortality rate $m(T)$ with temperature $T$.}
					\label{fig:m_vs_T}
				\end{figure}

				The effect of temperature on zooplankton mortality is illustrated in Figure \ref{fig:m_vs_T}. The figure shows that $m(T)$ increases monotonically with temperature over the considered range. For the parametric values considered, the mortality rate increases from approximately $0.038$ at $T=278$ K to approximately $0.169$ at $T=308$ K. Thus, a rise in temperature results in an exponential increase in the mortality rate of zooplankton.
				
			\textbf{Biological explanation:} Biologically, the curve describes how warming raises the death rate of the zooplankton. Higher temperatures increase respiration costs, intensify metabolic stress, and lower the solubility
					of dissolved oxygen. These effects accelerate the loss of zooplankton biomass. As the surface water warms, mortality overtakes the energy gained from grazing, and the zooplankton population is pushed toward decline.
				
\begin{figure}[H]
					\centering
					\begin{subfigure}[t]{0.48\textwidth}
						\centering
						\includegraphics[width=\textwidth]{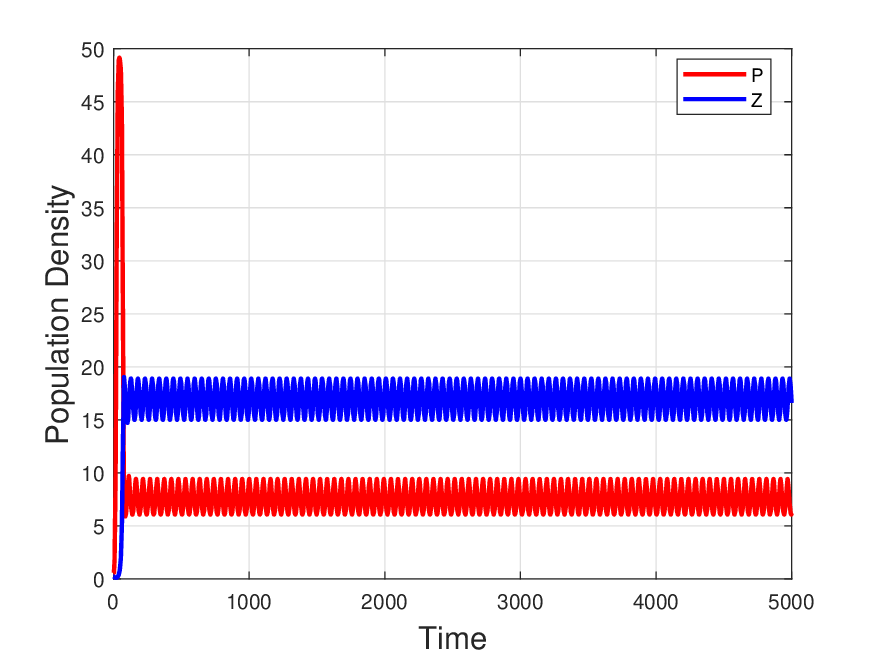}
						\caption{}
						\label{fig:unstable_time}
					\end{subfigure}
					\hfill
					\begin{subfigure}[t]{0.48\textwidth}
						\centering
						\includegraphics[width=\textwidth]{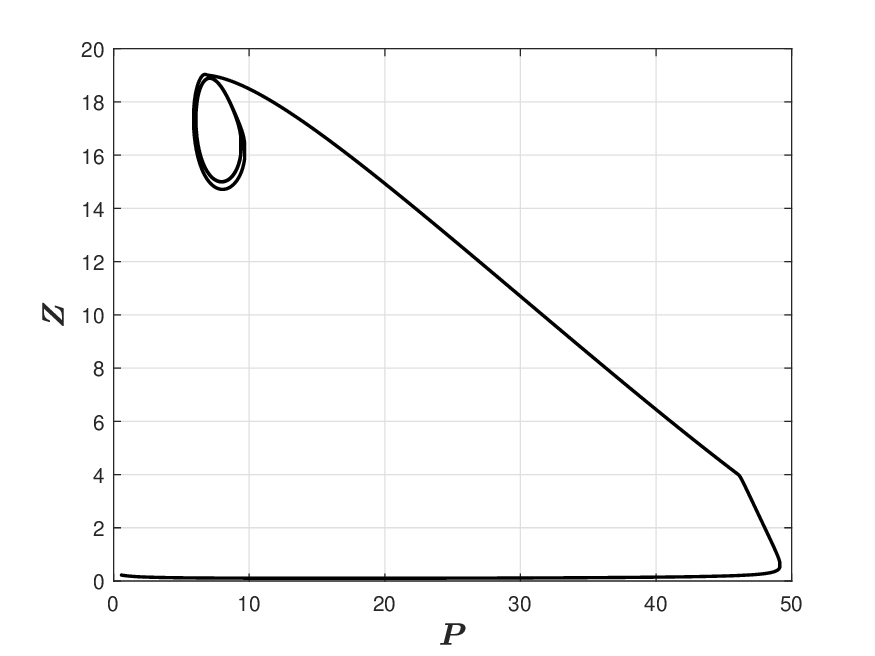}
						\caption{}
						\label{fig:unstable_PP}
					\end{subfigure}
					
					\vskip\baselineskip      
					
					\begin{subfigure}[t]{0.48\textwidth}
						\centering
						\includegraphics[width=\textwidth]{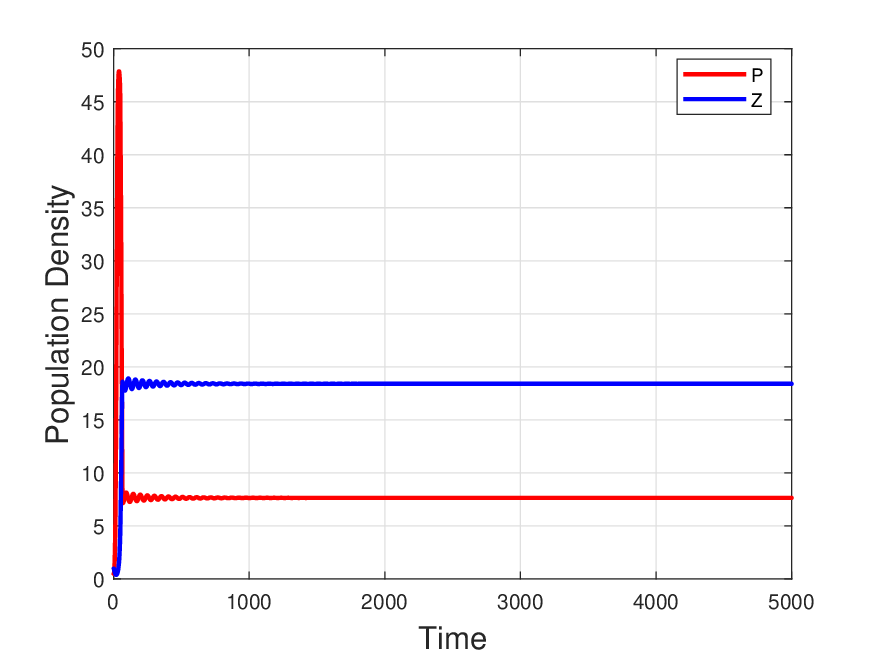}
						\caption{}
						\label{fig:stable_time}
					\end{subfigure}
					\hfill
					\begin{subfigure}[t]{0.48\textwidth}
						\centering
						\includegraphics[width=\textwidth]{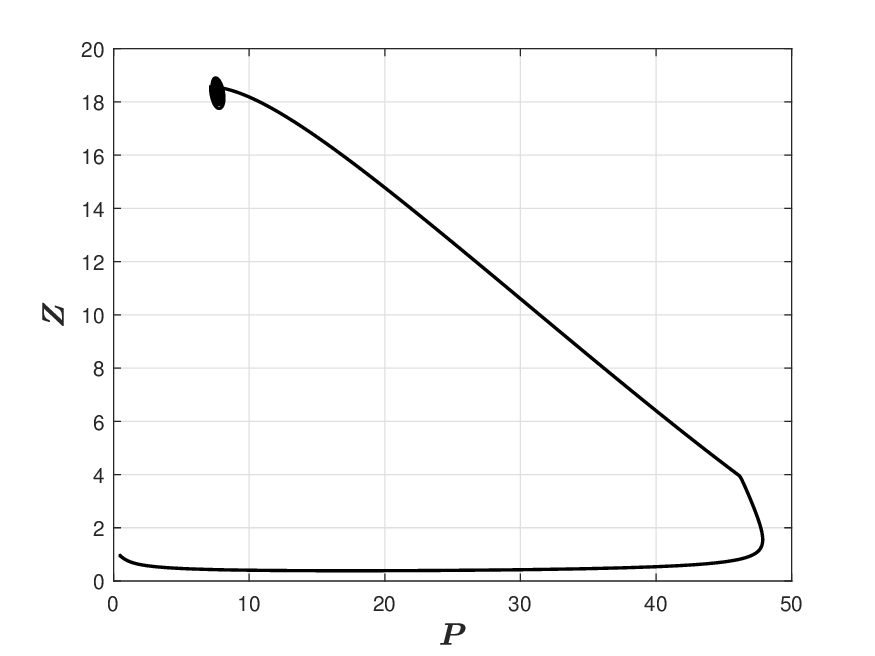}
						\caption{}
						\label{fig:stable_PP}
					\end{subfigure}
					
					\caption{Time series and phase plane diagrams for model system~(\ref{system}) at different values of the parameter $h$. Panels (a) and (b) correspond to $h=50.00<h^*$, while panels (c) and (d) correspond to $h=55.00>h^*$, where $h^*=53.7904$ is the critical Hopf bifurcation value. All other parametric values are given in Table~\ref{tab:system_parameters}.}
					\label{fig:time_PP}
				\end{figure}

			Figure~\ref{fig:time_PP} shows the time series and phase plane of the system~(\ref{system}) for two values of the half-saturation constant $h$, placed on either side of the Hopf value $h^{*}=53.79$. For $h=50.00$, the time series in Figure~\ref{fig:unstable_time} exhibit sustained oscillations in both phytoplankton and zooplankton populations. The corresponding phase-plane trajectory in Figure~\ref{fig:unstable_PP} approaches a closed orbit, indicating the presence of a stable periodic solution. Thus, for $h<h^*$, the coexistence equilibrium is unstable and the system exhibits persistent population oscillations. In contrast, when $h$ is increased to $55.00$, the oscillations gradually decay and both populations approach constant equilibrium values (Figure~\ref{fig:stable_time}). The corresponding phase-plane trajectory in Figure~\ref{fig:stable_PP} converges to a fixed point, indicating that the coexistence equilibrium is stable for $h>h^*$. These numerical results are consistent with the Hopf bifurcation established in Theorem~\ref{thm:hopf}. As the parameter $h$ crosses the critical value $h^*=53.7904$, the system undergoes a qualitative transition from persistent oscillatory dynamics to stable coexistence. In particular, the case $h=50.00<h^*$ demonstrates the oscillatory regime, whereas the case $h=55.00>h^*$ represents the stable regime beyond the bifurcation point. The numerical simulations therefore provide direct dynamical evidence for the stability exchange associated with the Hopf bifurcation.
				
\begin{figure}[H]
					\centering
					\begin{subfigure}[t]{0.48\textwidth}
						\centering
						\includegraphics[width=\textwidth]{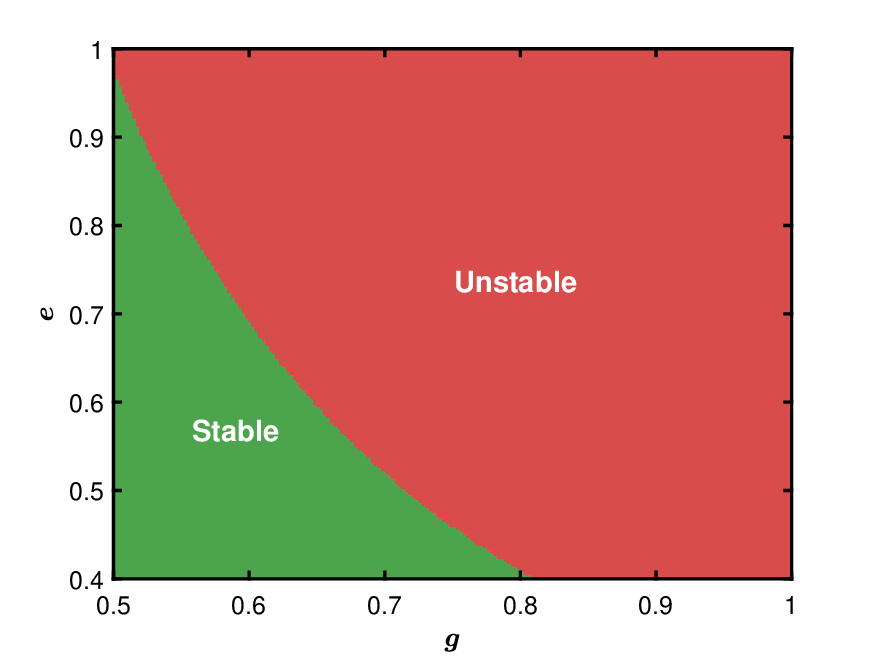}
						\caption{}
						\label{fig:ge}
					\end{subfigure}
					\hfill
					\begin{subfigure}[t]{0.48\textwidth}
						\centering
						\includegraphics[width=\textwidth]{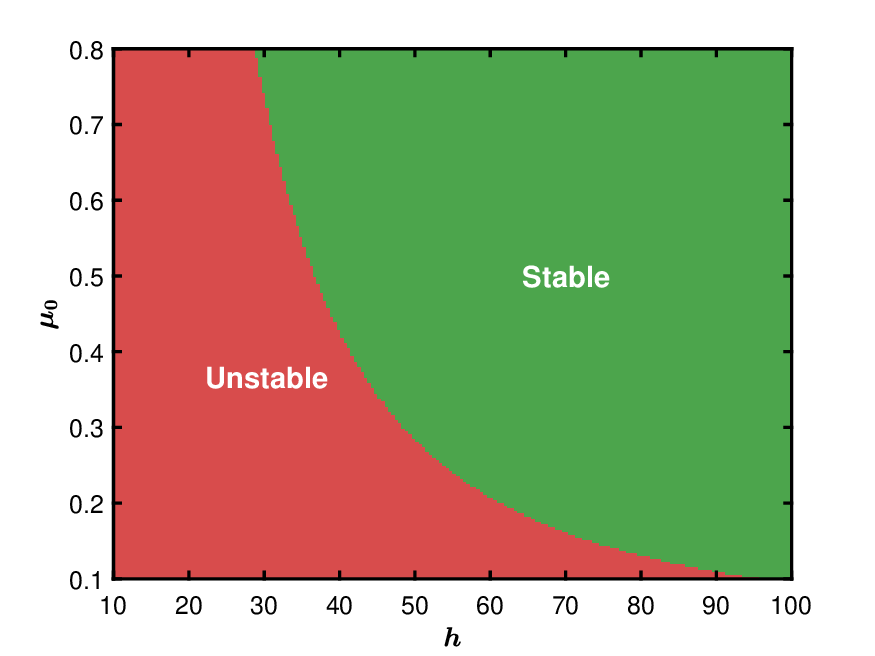}
						\caption{}
						\label{fig:hmu}
					\end{subfigure}
					
					\vskip\baselineskip      
					
					\begin{subfigure}[t]{0.48\textwidth}
						\centering
						\includegraphics[width=\textwidth]{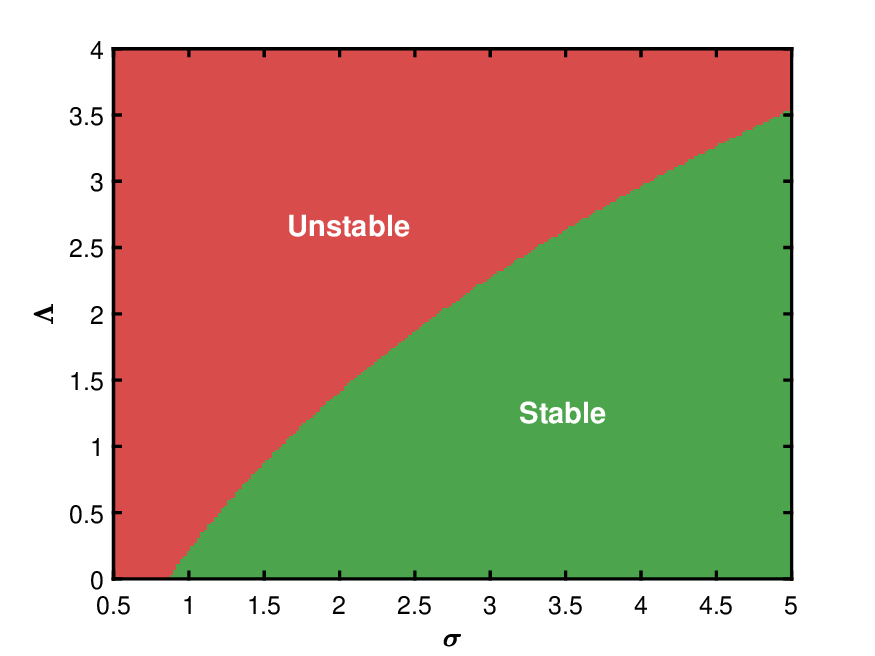}
						\caption{}
						\label{fig:sigma}
					\end{subfigure}
					\hfill
					\begin{subfigure}[t]{0.48\textwidth}
						\centering
						\includegraphics[width=\textwidth]{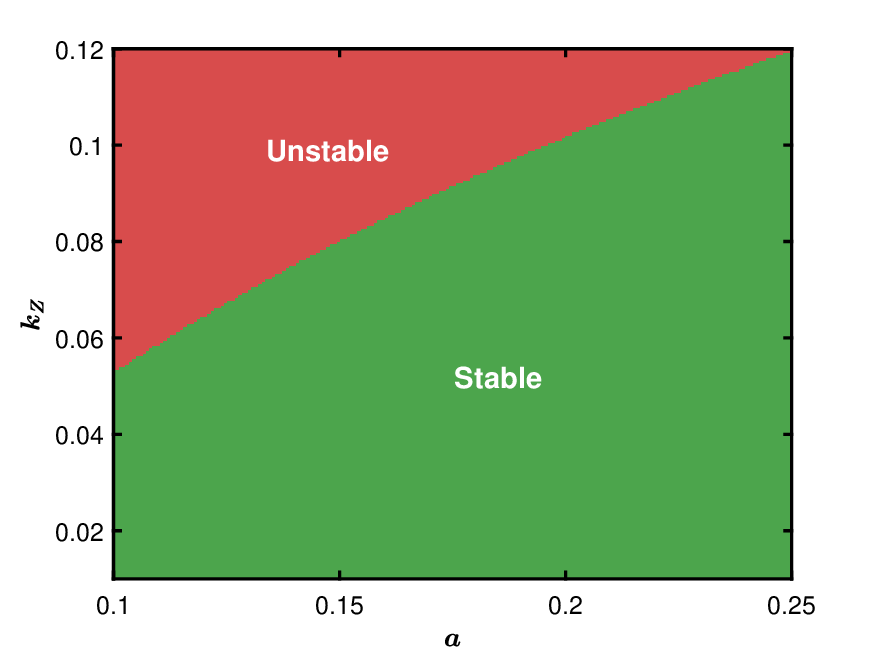}
						\caption{}
						\label{fig:akz}
					\end{subfigure}
					
					\caption{Two parameter bifurcation diagrams of system~(\ref{system}) in the (a) $(g,e)$, (b) $(h,\mu_0)$, (c) $(\sigma,\Lambda)$ and (d) $(a, k_Z)$ planes. The green and red regions represent stable and unstable dynamical regimes, respectively. All other parametric values are given in Table~\ref{tab:system_parameters}.}
					\label{fig:two_param}
				\end{figure}

			To further investigate the combined influence of model parameters on the stability of the phytoplankton-zooplankton system, two-parameter bifurcation diagrams are presented in Figure~\ref{fig:two_param}. The green and red regions correspond to stable and unstable regimes, respectively, thereby illustrating how the stability of the coexistence state changes under simultaneous variations of two parameters while the remaining parameters are fixed. Figure~\ref{fig:ge} shows the stability region in the $(g,e)$ plane. The diagram indicates that the system is stable for relatively smaller values of both parameters, whereas increasing $g$ and $e$ simultaneously can move the system into the unstable regime. The boundary separating the two regions demonstrates that the stabilizing or destabilizing effect of one parameter depends on the value of the other parameter. Thus, grazing intensity and assimilation efficiency jointly regulate the interaction between phytoplankton consumption and zooplankton production. Figure~\ref{fig:hmu} illustrates the stability distribution in the $(h,\mu_0)$ plane. A broad unstable region occurs for relatively smaller values of $h$ and $\mu_0$, whereas the system becomes stable as the values of these parameters increase sufficiently. The stable boundary indicates that the effect of the maximum phytoplankton growth rate depends strongly on the grazing saturation parameter. This result highlights the importance of the balance between phytoplankton production and zooplankton grazing in determining whether the coexistence equilibrium remains stable. Figure~\ref{fig:sigma} presents the stability diagram in the $(\sigma^{2},\Lambda)$ plane. The unstable region occupies the parameter range associated with relatively smaller values of $\sigma^{2}$ and larger values of $\Lambda$, whereas stability is obtained over a larger region toward higher values of $\sigma^{2}$. The curved stable boundary demonstrates that the combined thermal effects are not independent; a change in one of the parametric values can modify the range of values of the other parameter for which stable coexistence is maintained. Hence, the thermal environment can substantially influence the stability properties of the aquatic community through its effects on phytoplankton growth. Figure~\ref{fig:akz} shows the stability distribution in the $(a,k_Z)$ plane. The stable region is mainly associated with larger values of $a$ and smaller values of $k_Z$, whereas increasing the temperature sensitivity of zooplankton mortality shifts the system toward the unstable regime.
				
			\textbf{Biological explanation:}
					Biologically, these two-parameter diagrams demonstrate that the stability of phytoplankton-zooplankton coexistence is governed by the combined action of trophic interactions and temperature-dependent processes. The $(g,e)$ diagram shows that strong and efficient grazing destabilizes the coexistence, while weak or inefficient grazing keeps it steady. It emphasizes the role of grazing and zooplankton assimilation in regulating trophic interaction. The $(h,\mu_0)$ diagram highlights the balance between phytoplankton productivity and grazing saturation. The $(\sigma,\Lambda)$ diagram shows that an increase in the anthropogenic greenhouse warming offset $\Lambda$ destabilizes the system, whereas an increase in $\sigma$ promotes stability. The $(a,k_Z)$ diagram demonstrates that the stronger temperature sensitivity of zooplankton mortality can promote instability, whereas the cooling coefficient $a$ acts as a stabilizing parameter. Overall, the results indicate that relatively small changes in combinations of ecological and environmental parameters may shift the system between stable and unstable regimes, emphasizing the importance of considering multiple interacting mechanisms when assessing the resilience of aquatic ecosystems.
				
						\section{Conclusion}\label{Sec6}
						In this study, we have developed and analyzed a nonlinear mathematical model to investigate the influence of global warming on the dynamics of a phytoplankton-zooplankton system. The proposed model system considers surface water temperature as a dynamic variable and incorporates the cooling effect associated with the biological carbon pump, thereby establishing a reciprocal relationship between climatic conditions and plankton population dynamics. Earlier studies often treat temperature as a fixed parameter or omit this biothermal feedback; to address this gap and our objective of linking thermal limits with tipping dynamics, we formulate a coupled framework capturing both trophic interactions and climate feedback. The use of a smooth temperature-limited growth function modeled via a bump function and fitted to data ensures a more realistic representation of phytoplankton responses under extreme thermal conditions. The exponential temperature dependence of zooplankton mortality reflects the increasing physiological stress experienced by zooplankton under warming conditions.
						
						The mathematical properties of the proposed system are investigated through the analysis of positivity, boundedness, and permanence of solutions. The existence and stability of biologically feasible equilibrium points are examined, along with the thermal ceilings and feedback loop condition where warming beyond the optimum weakens biogenic cooling and destabilizes coexistence. The bifurcation analysis identifies the half-saturation constant for zooplankton ingestion as an important parameter regulating the stability of plankton coexistence. Smaller values of the half-saturation constant promote sustained population oscillations due to stronger grazing interactions, whereas an increase beyond the critical value leads to stable coexistence. Furthermore, the occurrence of a transcritical bifurcation with respect to zooplankton assimilation efficiency reveals the existence of a critical threshold governing the ability of zooplankton to invade the phytoplankton-only state. These findings demonstrate that changes in trophic interactions can substantially alter the structure and stability of plankton communities.
						
						The numerical simulations validate the analytical findings and provide further insights into the ecological consequences of temperature variation. Phytoplankton growth remains favorable within a specific thermal range but declines sharply near its boundaries, whereas zooplankton mortality increases exponentially with temperature. These contrasting thermal responses suggest that ocean warming may disrupt the balance between primary production and consumption, with potential consequences for energy transfer across marine food webs. The time series and phase portraits illustrate the transition from sustained oscillatory dynamics to stable coexistence, supporting the analytical findings associated with Hopf bifurcation.
						
						The two-parameter bifurcation diagrams further reveal that ecosystem stability is governed not by individual ecological or environmental factors alone but by their combined effects. Strong grazing interactions coupled with higher assimilation efficiency can destabilize the coexistence equilibrium point, while an appropriate balance between phytoplankton productivity and grazing saturation promotes stability. Anthropogenic warming and increased thermal sensitivity of zooplankton mortality are found to have destabilizing influences within the investigated parameter ranges. In contrast, stronger biothermal cooling associated with plankton-mediated carbon sequestration can enhance system stability. Furthermore, the investigation of thermal constraints on the existence of the coexistence equilibrium point and the derivation of fold and hysteresis conditions provide a theoretical basis for exploring abrupt ecological transitions, bistability, and potential hysteresis under changing climatic conditions.
						
						Overall, the present study demonstrates the importance of incorporating reciprocal feedbacks between temperature and biological processes when investigating the dynamical behavior of marine ecosystems. The findings suggest that the resilience of plankton communities under global warming depends on the complex interplay between thermal tolerance, trophic interactions, mortality, and biological carbon sequestration. Although the proposed model provides a theoretical framework for understanding temperature-induced ecological transitions, real marine ecosystems are influenced by additional factors, including nutrient availability, ocean circulation, seasonal temperature variations, and spatial heterogeneity. Future investigations could incorporate these processes, together with empirical parameter estimation and model validation, to develop a more comprehensive understanding of plankton dynamics and marine ecosystem responses to ongoing climate change.
					\subsection{Future direction}
					Future work can extend this framework by fitting the coupled $T$--$P$--$Z$ model to real phytoplankton, zooplankton, and temperature datasets for systematic parameter estimation, incorporating reaction--diffusion terms to capture spatial patterns and transport effects, and introducing time delays to examine how physiological or climatic lags modify bifurcation and hysteresis thresholds.
				
				\bibliographystyle{unsrt}
				\bibliography{aquatic}

@misc{noaaoceanoxygen,
	author       = {{National Oceanic and Atmospheric Administration}},
	title        = {How much oxygen comes from the ocean?},
	year         = {2021},
	howpublished = {\url{https://oceanservice.noaa.gov/facts/ocean-oxygen.html}},
	note         = {NOAA National Ocean Service Office}
}

@article{falkowski1998biogeochemical,
	author       = {Falkowski, Paul G. and Barber, Richard T. and Smetacek, Victor},
	title        = {Biogeochemical controls and feedbacks on ocean primary production},
	journal      = {Science},
	volume       = {281},
	number       = {5374},
	pages        = {200--206},
	year         = {1998},
	publisher    = {American Association for the Advancement of Science},
	doi          = {10.1126/science.281.5374.200}
}

@article{behrenfeld2006climate,
	author       = {Behrenfeld, Michael J. and O'Malley, Robert T. and Siegel, David A. and McClain, Charles R. and Sarmiento, Jorge L. and Feldman, Gene C. and Milligan, Allen J. and Falkowski, Paul G. and Letelier, Ricardo M. and Boss, Emmanuel},
	title        = {Climate-driven trends in contemporary ocean productivity},
	journal      = {Nature},
	volume       = {444},
	number       = {7120},
	pages        = {752--755},
	year         = {2006},
	publisher    = {Nature Publishing Group},
	doi          = {10.1038/nature05317}
}

@incollection{ipcc2021physical,
	author       = {IPCC},
	title        = {Summary for Policymakers},
	booktitle    = {Climate Change 2021: The Physical Science Basis. Contribution of Working Group I to the Sixth Assessment Report of the Intergovernmental Panel on Climate Change},
	publisher    = {Cambridge University Press},
	address      = {Cambridge, United Kingdom and New York, NY, USA},
	pages        = {3--32},
	year         = {2021},
	doi          = {10.1017/9781009157896.001}
}

@article{cheng2022another,
	author       = {Cheng, Lijing and Abraham, John and Trenberth, Kevin E. and Fasullo, John and Boyer, Tim and Locarnini, Ricardo and Zhang, Bin and Yu, Fujiang and Wan, Liying and Chen, Xingrong and others},
	title        = {Another year of record heat for the oceans},
	journal      = {Advances in Atmospheric Sciences},
	volume       = {39},
	number       = {3},
	pages        = {373--378},
	year         = {2022},
	publisher    = {Springer},
	doi          = {10.1007/s00376-022-1461-3}
}

@article{upadhyay2018effect,
	author       = {Upadhyay, Ranjit Kumar and Roy, Parimita and Parshad, Rana D.},
	title        = {Effect of water temperature on the dynamic behavior of phytoplankton--zooplankton model},
	journal      = {Journal of Applied Mathematics and Computing},
	volume       = {58},
	number       = {1},
	pages        = {585--607},
	year         = {2018},
	publisher    = {Springer},
	doi          = {10.1007/s12190-017-1158-7}
}

@article{zhao2020effect,
	author       = {Zhao, Qiuyue and Liu, Shutang and Niu, Xinglong},
	title        = {Effect of water temperature on the dynamic behavior of phytoplankton--zooplankton model},
	journal      = {Applied Mathematics and Computation},
	volume       = {378},
	pages        = {125211},
	year         = {2020},
	publisher    = {Elsevier},
	doi          = {10.1016/j.amc.2020.125211}
}

@article{sekerci2015mathematical,
	author       = {Sekerci, Yadigar and Petrovskii, Sergei},
	title        = {Mathematical modelling of plankton--oxygen dynamics under the climate change},
	journal      = {Bulletin of Mathematical Biology},
	volume       = {77},
	number       = {12},
	pages        = {2325--2353},
	year         = {2015},
	publisher    = {Springer},
	doi          = {10.1007/s11538-015-0126-0}
}

@article{upadhyay2019spatial,
	author       = {Upadhyay, Ranjit Kumar and Kumari, Sarita and Kumar, Pramod and Rai, Vikas},
	title        = {Spatial distribution of microalgae in marine systems: A reaction--diffusion model},
	journal      = {Ecological Complexity},
	volume       = {39},
	pages        = {100771},
	year         = {2019},
	publisher    = {Elsevier},
	doi          = {10.1016/j.ecocom.2019.100771}
}

@article{sarkar2025modeling,
	author       = {Sarkar, Kankan and Nieto, Juan J. and Khajanchi, Subhas and Mali, Prakash Chandra},
	title        = {Modeling the influence of global warming on carbon, phytoplankton, and zooplankton dynamics},
	journal      = {Scientific Reports},
	volume       = {15},
	number       = {1},
	pages        = {17911},
	year         = {2025},
	publisher    = {Nature Publishing Group UK London},
	doi          = {10.1038/s41598-025-17911-x}
}

@book{perko2001differential,
	author    = {Perko, Lawrence},
	title     = {Differential Equations and Dynamical Systems},
	edition   = {3},
	series    = {Texts in Applied Mathematics},
	volume    = {7},
	publisher = {Springer},
	address   = {New York},
	year      = {2001},
	doi       = {10.1007/978-1-4613-0003-8}
}

@article{eppley1972temperature,
	title={Temperature and phytoplankton growth in the sea},
	author={Eppley, Richard W},
	journal={Fishery Bulletin},
	volume={70},
	number={4},
	pages={1063--1085},
	year={1972}
}

@article{rose2007effect,
	title={The effect of temperature on the physiological processes of plankton and its ecological implications},
	author={Rose, J M and Caron, D A},
	journal={Limnology and Oceanography},
	volume={52},
	number={2},
	pages={886--895},
	year={2007}
}

@article{thomas2012environment,
	title={A global pattern of thermal adaptation in marine phytoplankton},
	author={Thomas, Mridul K and Kremer, Colin T and Klausmeier, Christopher A and Litchman, Elena},
	journal={Science},
	volume={338},
	number={6110},
	pages={1085--1088},
	year={2012}
}

@article{hirst2003growth,
	title={Growth of marine planktonic copepods: global rates and patterns in relation to chlorophyll a, temperature, and body weight},
	author={Hirst, Andrew G and Bunker, Abigail J},
	journal={Limnology and Oceanography},
	volume={48},
	number={5},
	pages={1988--2010},
	year={2003}
}

@article{savage2004effects,
	title={Effects of body size and temperature on population growth},
	author={Savage, Van M and Gillooly, James F and Brown, James H and West, Geoffrey B and Charnov, Eric L},
	journal={The American Naturalist},
	volume={163},
	number={3},
	pages={429--441},
	year={2004}
}

@article{haney1971surface,
	title={Surface thermal boundary condition for ocean circulation models},
	author={Haney, Robert L},
	journal={Journal of Physical Oceanography},
	volume={1},
	number={4},
	pages={241--248},
	year={1971}
}

@article{kraus1967one-dimensional,
	title={One-dimensional model of the seasonal thermocline: II. The general theory and its consequences},
	author={Kraus, E B and Turner, J S},
	journal={Tellus},
	volume={19},
	number={1},
	pages={98--106},
	year={1967}
}

@article{zhao2022cell,
	title={The cell cycle of phytoplankton: A review},
	author={Zhao, Peng-Zhen and Ouyang, Long-Ling and Shen, Ang-Lu and Wang, Yun-Long},
	journal={Journal of the World Aquaculture Society},
	volume={53},
	number={4},
	pages={799--815},
	year={2022},
	publisher={Wiley Online Library}
}

@article{cheng2024new,
	title={New record ocean temperatures and related climate indicators in 2023},
	author={Cheng, Lijing and Abraham, John and Trenberth, Kevin E and Boyer, Tim and Mann, Michael E and Zhu, Jiang and Wang, Fan and Yu, Fujiang and Locarnini, Ricardo and Fasullo, John and others},
	journal={Advances in Atmospheric Sciences},
	volume={41},
	number={6},
	pages={1068--1082},
	year={2024},
	publisher={Springer}
}

@article{jurado2015vibrational,
	title={Vibrational-vibrational and vibrational-thermal energy transfers of CO2 with N2 from MIPAS high-resolution limb spectra},
	author={Jurado-Navarro, {\'A}ngel Aythami and L{\'o}pez-Puertas, Manuel and Funke, Bernd and Garc{\'\i}a-Comas, Maia and Gardini, Angela and Stiller, GP and Clarmann, T von},
	journal={Journal of Geophysical Research: Atmospheres},
	volume={120},
	number={15},
	pages={8002--8022},
	year={2015},
	publisher={Wiley Online Library}
}

@article{chen2005nonlinear,
	title={On a nonlinear nonautonomous predator--prey model with diffusion and distributed delay},
	author={Chen, Fengde},
	journal={Journal of Computational and Applied Mathematics},
	volume={180},
	number={1},
	pages={33--49},
	year={2005},
	publisher={Elsevier}
}

@article{thomas2012global,
	title={A global pattern of thermal adaptation in marine phytoplankton},
	author={Thomas, Mridul K and Kremer, Colin T and Klausmeier, Christopher A and Litchman, Elena},
	journal={Science},
	volume={338},
	number={6110},
	pages={1085--1088},
	year={2012},
	doi={10.1126/science.1224836}
}

@article{grimaud2017modeling,
	title={Modeling the temperature effect on the specific growth rate of phytoplankton: a review},
	author={Grimaud, Ga{\"e}lle M and Mairet, Francis and Sciandra, Antoine and Bernard, Olivier},
	journal={Reviews in Environmental Science and Bio/Technology},
	volume={16},
	number={4},
	pages={625--645},
	year={2017},
	doi={10.1007/s11157-017-9443-0}
}

@article{buesseler2020metrics,
	title={Metrics that matter for assessing the ocean biological carbon pump},
	author={Buesseler, Ken O and Boyd, Philip W and Black, Erin E and Siegel, David A},
	journal={Proceedings of the National Academy of Sciences},
	volume={117},
	number={18},
	pages={9679--9687},
	year={2020},
	doi={10.1073/pnas.1918114117}
}

@article{boscolo2018temperature,
	author  = {Boscolo-Galazzo, Flavia and Crichton, Katherine A. and Barker, Stephen and Pearson, Paul N.},
	title   = {Temperature dependency of metabolic rates in the upper ocean: {A} positive feedback to global climate change?},
	journal = {Global and Planetary Change},
	year    = {2018},
	volume  = {170},
	pages   = {201--212},
	doi     = {10.1016/j.gloplacha.2018.08.017}
}

@article{edwards2004impact,
	author  = {Edwards, Martin and Richardson, Anthony J.},
	title   = {Impact of climate change on marine pelagic phenology and trophic mismatch},
	journal = {Nature},
	year    = {2004},
	volume  = {430},
	number  = {7002},
	pages   = {881--884},
	doi     = {10.1038/nature02808}
}

@article{edwards2013impacts,
	author  = {Edwards, Martin and Bresnan, Eileen and Cook, Kathryn and Heath, Mike and Helaouet, Pierre and Lynam, Christopher and Raine, Robin and Widdicombe, Claire},
	title   = {Impacts of climate change on plankton},
	journal = {MCCIP Science Review},
	year    = {2013},
	pages   = {98--112},
	doi     = {10.14465/2013.arc12.098-112}
}

@article{doney2012climate,
	author  = {Doney, Scott C. and Ruckelshaus, Mary and Duffy, J. Emmett and Barry, James P. and Chan, Francis and English, Chad A. and Galindo, Heather M. and Grebmeier, Jacqueline M. and Hollowed, Anne B. and Knowlton, Nancy and Polovina, Jeffrey and Rabalais, Nancy N. and Sydeman, William J. and Talley, Lynne D.},
	title   = {Climate Change Impacts on Marine Ecosystems},
	journal = {Annual Review of Marine Science},
	year    = {2012},
	volume  = {4},
	pages   = {11--37},
	doi     = {10.1146/annurev-marine-041911-111611}
}

@article{hutchins2024feedbacks,
	author  = {Hutchins, David A. and Tagliabue, Alessandro},
	title   = {Feedbacks between phytoplankton and nutrient cycles in a warming ocean},
	journal = {Nature Geoscience},
	year    = {2024},
	volume  = {17},
	number  = {6},
	pages   = {495--502},
	doi     = {10.1038/s41561-024-01454-w}
}

@article{zhou2026turing,
	author  = {Zhou, Yibo and Zhang, Yiwen and Li, Yanqiu},
	title   = {Turing--{H}opf bifurcation in a diffusive temperature--phytoplankton system with delay},
	journal = {Journal of Mathematical Chemistry},
	year    = {2026},
	volume  = {64},
	number  = {6}
}

@article{hutson1992permanence,
	title={Permanence and the dynamics of biological systems},
	author={Hutson, Vivian and Schmitt, Klaus},
	journal={Mathematical Biosciences},
	volume={111},
	number={1},
	pages={1--71},
	year={1992},
	publisher={Elsevier}
}

@book{ahmad1999theory,
	title={Theory of Ordinary Differential Equations with Applications in Biology and Engineering},
	author={Ahmad, Shair and Rao, M. Rama Mohana},
	year={1999},
	publisher={Affiliated East-West Press},
	address={New Delhi},
	isbn={978-8185938943}
}

@article{butterwick2005diversity,
	title={Diversity in the influence of temperature on the growth rates of freshwater algae, and its ecological relevance},
	author={Butterwick, C and Heaney, SI and Talling, JF},
	journal={Freshwater Biology},
	volume={50},
	number={2},
	pages={291--300},
	year={2005},
	publisher={Wiley Online Library}
}

@article{mieruch2010new,
	title={A new method of describing phytoplankton blooms: Examples from Helgoland Roads},
	author={Mieruch, S and Freund, JA and Feudel, U and Boersma, Maarten and Janisch, S and Wiltshire, Karen Helen},
	journal={Journal of Marine Systems},
	volume={79},
	number={1-2},
	pages={36--43},
	year={2010},
	publisher={Elsevier}
}

@article{sarker2017phytoplankton,
	title={Phytoplankton carrying capacity: is this a viable concept for coastal seas?},
	author={Sarker, Subrata and Wiltshire, Karen H},
	journal={Ocean \& Coastal Management},
	volume={148},
	pages={1--8},
	year={2017},
	publisher={Elsevier}
}

@article{edvardsen2002zooplankton,
	title={Zooplankton population dynamics: measuring in situ growth and mortality rates using an Optical Plankton Counter},
	author={Edvardsen, Are and Zhou, Meng and Tande, Kurt S and Zhu, Yiwu},
	journal={Marine Ecology Progress Series},
	volume={227},
	pages={205--219},
	year={2002}
}

@article{abe2013variation,
	title={Variation in assimilation efficiencies of dominant Neocalanus and Eucalanus copepods in the subarctic Pacific: Consequences for population structure models},
	author={Abe, Yoshiyuki and Natsuike, Masafumi and Matsuno, Kohei and Terui, Takeshi and Yamaguchi, Atsushi and Imai, Ichiro},
	journal={Journal of experimental marine biology and ecology},
	volume={449},
	pages={321--329},
	year={2013},
	publisher={Elsevier}
}

@article{boyd2013marine,
	title={Marine phytoplankton temperature versus growth responses from polar to tropical waters--outcome of a scientific community-wide study},
	author={Boyd, Philip W and Rynearson, Tatiana A and Armstrong, Evelyn A and Fu, Feixue and Hayashi, Kendra and Hu, Zhangxi and Hutchins, David A and Kudela, Raphael M and Litchman, Elena and Mulholland, Margaret R and others},
	journal={PloS one},
	volume={8},
	number={5},
	pages={e63091},
	year={2013},
	publisher={Public Library of Science, San Francisco, USA}
}

@article{stel2009phytoplankton,
	title={Phytoplankton growth rate and zooplankton grazing in the western part of the Black Sea in the autumn period},
	author={Stel’makh, LV and Babich, II and Tugrul, S and Moncheva, S and Stefanova, K},
	journal={Oceanology},
	volume={49},
	number={1},
	pages={83--92},
	year={2009},
	publisher={Springer}
}
			\end{document}